\documentclass[11pt]{article}
\usepackage{authblk, amsmath, openbib, epsf, graphicx}
\usepackage[numbers,sort&compress]{natbib}
\setcitestyle{numbers,square}
\usepackage[colorlinks=true, citecolor=blue, linkcolor=blue, urlcolor=blue]{hyperref}
\usepackage{doi}
\usepackage{amsmath,amssymb}
\usepackage{mathrsfs}
\usepackage{booktabs,dcolumn}
\usepackage{caption}
\usepackage{subcaption}
\usepackage{threeparttable}
\usepackage{booktabs}
\usepackage{rotating,booktabs}
\usepackage[normalem]{ulem}  
\usepackage{indentfirst}
\usepackage{array}
\usepackage{times}
\usepackage[usenames]{color}
\usepackage{psfrag,graphicx}
\usepackage{eso-pic}
\usepackage{graphicx}
\usepackage{type1cm}
\usepackage{bm}
\usepackage{float}
\usepackage{multirow}
\usepackage{silence}
\usepackage{color}
\usepackage{appendix} 
\usepackage{orcidlink} 

\usepackage{newtxtext,newtxmath} 

\usepackage{amsmath, amssymb}
\usepackage{xcolor}  

\newcommand{\utwi}[1]{\mbox{\boldmath $ #1$}}

\def\cb{\color{blue}}

\date{}
\begin{document}
\begin{titlepage}
\title{\Large Modeling and Forecasting Financial Tail Risk with Scale-Mixture Skew-t Innovations}
\author{Cathy W. S. Chen$^{1}$\orcidlink{0000-0001-8727-8168}\thanks{Corresponding author: Cathy W.S. Chen, E-mail: \href{mailto:chenws@mail.fcu.edu.tw}{chenws@mail.fcu.edu.tw}}, Edward M. H. Lin$^{2}$\orcidlink{0000-0003-3857-0386}, and 
Yasuhiro Omori$^{3}$\orcidlink{0000-0002-7896-6177}\\
$^{1}$Department of Statistics, Feng Chia University, Taiwan \\
$^{2}$Department of Statistics, Tunghai University, Taiwan\\
$^{3}$ Faculty of Economics, University of Tokyo, Japan
}

\maketitle
\setcounter{page}{1}

\begin{abstract}
This study proposes a generalized skewed distribution based on a scale mixture of normals, combined with exponential GARCH dynamics, to capture volatility persistence, skewness, and heavy tails within a coherent framework for joint Value-at-Risk (VaR) and Expected Shortfall (ES) forecasting. 
By estimating the skewness parameter separately from the target quantile, while retaining the asymmetric Laplace distribution as a special case, the proposed framework provides greater flexibility in capturing tail asymmetry and improves tail-risk characterization. We adopt a Bayesian approach for parameter estimation and forecasting, which accounts for parameter uncertainty. In addition, we introduce a penalized quantile score with a data-driven calibration of the penalty weight, improving tail-risk evaluation by jointly accounting for loss magnitude and violation-rate accuracy. A simulation study is conducted to examine the performance of the proposed Bayesian estimation procedure and forecasting framework. In the empirical application, Brent crude oil futures provide a challenging testbed for assessing the robustness of VaR and ES models under heavy-tailed, skewed, and highly volatile market conditions.

\vspace{0.5cm} \noindent{Keywords}: Bayesian inference, generalized skewed distribution, scale mixture of normals, penalized quantile score, Value-at-Risk, Expected Shortfall
\end{abstract}
\end{titlepage}

\section{Introduction}

The Basel II and Basel III regulatory frameworks establish minimum capital
requirements, stress testing, scenario analysis, and rigorous backtesting for
internal models to ensure accurate risk identification and effective risk
mitigation. Within this context, the Basel Accords emphasize the importance of
accurate forecasting of Value-at-Risk (VaR) and Expected Shortfall (ES), both
for sound risk management practices and for meeting regulatory compliance and
model approval standards.

VaR and ES are widely used measures of downside market risk. However, accurate
forecasting of these quantities remains challenging because financial returns
often exhibit asymmetry, heavy tails, and changing tail behavior during periods
of market stress. Volatility forecasting and tail-risk forecasting therefore
address related but distinct aspects of financial risk. While volatility
describes the conditional scale of return variation, VaR and ES depend on the
behavior of the lower tail of the conditional return distribution. Hence,
accurate volatility dynamics alone do not necessarily lead to accurate VaR and
ES forecasts. Reliable tail-risk forecasting also requires models that capture
distributional features such as skewness, heavy tails, and stress-period tail
behavior.

Motivated by these challenges, \citet{Taylor2019} proposes the ES-CAViaR
model, which extends the CAViaR framework of \citet{JBES2004} from VaR
forecasting to the joint forecasting of VaR and ES.
The model combines quantile regression with maximum likelihood estimation under an asymmetric skewed Laplace (ASL) density, allowing the two risk measures to be estimated simultaneously within a coherent framework. Subsequent extensions of this class of models have been developed mainly within a Bayesian framework, incorporating intraday volatility \citep{RES2023}, long-memory effects \citep{Chen2024}, nonlinear dynamics \citep{ASMBI2025}, and overnight information \citep{Chen2024}. Related non-Bayesian extensions have also been proposed; see, for example, \citep{Liu2026}.

The ASL distribution is analytically convenient and closely linked to quantile estimation and quantile regression \citep{Yu2005}. However, its flexibility remains limited for capturing higher-order distributional features such as skewness and kurtosis. Although the ES-CAViaR framework provides a coherent approach for jointly forecasting VaR and ES, its reliance on the ASL distribution may restrict its ability to capture the complex features of financial returns and their tail behavior. This motivates the use of a broader class of flexible distributions that can better accommodate the empirical characteristics of return series, including heavy tails, skewness, and asymmetries in the conditional distribution. Parametric location-scale models provide an alternative route for VaR and ES forecasting by combining a conditional mean, a volatility specification, and an assumed innovation distribution. 

In response to these issues, this study adopts the skew-$t$ family of \citet{CJS2014} as a more flexible distributional framework for tail risk forecasting.  The proposed skewed distribution is constructed within the scale mixture of normals (SMN) framework, which allows flexible modeling of skewness and heavy-tailed behavior. By accommodating both features while retaining the asymmetric Laplace density (ALD) as a special case, the proposed framework generalizes commonly used quantile-based models and provides greater flexibility for modeling financial returns. It offers richer distributional characteristics and improves tail-risk modeling.  The target skew-$t$ distribution introduces asymmetry through the VaR-related quantile parameter rather than through a global moment-based skewness measure. This structure allows the lower-tail behavior relevant to VaR and ES forecasting to be modeled more directly, thereby providing a flexible framework for characterizing extreme financial losses.

We incorporate an exponential generalized autoregressive conditional heteroskedasticity (EGARCH) specification to model volatility dynamics, while the skew-$t$ distribution captures skewness and heavy tails.
 Compared with the standard skew-$t$ EGARCH model, which relies on a fixed parametric form, the proposed framework adopts a generalized skewed distribution within the SMN class. This allows a wider range of distributional shapes and more flexible modeling of skewness and tail behavior.

We adopt a Bayesian framework for parameter estimation and VaR-ES forecasting due to its ability to account for parameter uncertainty in such non-Gaussian settings \citep[see, e.g.,][]{Ecosta2023, ASMBI2025}. In this model, the likelihood surface may be complex, which can pose challenges to the stability of classical estimation methods. The Bayesian approach provides full posterior distributions of the parameters, leading to more robust inference and naturally yielding predictive distributions for returns. This facilitates direct computation of VaR and ES as posterior predictive quantities, allowing for a unified treatment of estimation and forecasting uncertainty.
Closely related to our work, \citet{ChenGerlachLu2012} propose a Bayesian
VaR-ES forecasting framework based on the asymmetric Laplace distribution,
with GJR-GARCH volatility dynamics and a time-varying shape parameter updated
through an exponentially weighted moving average scheme. In contrast, we adopt a generalized skew heavy-tailed distribution and combine it with a logarithmic EGARCH-type conditional scale equation for quantile deviations. The skewness parameter is estimated directly within the Bayesian framework, which allows uncertainty in asymmetry and tail-risk forecasts to be
incorporated into posterior inference.

For the empirical study, Brent crude oil futures provide a challenging
testbed to assess the robustness of tail risk models. Their returns
exhibit volatility clustering, abrupt downside movements, and heavy-tailed
behavior, driven by global demand conditions, supply disruptions, geopolitical
tensions, and macroeconomic uncertainty. The presence of severe stress periods in the out-of-sample period further allows us to assess the relative performance of the proposed model and the four competing models in producing reliable tail-risk forecasts under changing market conditions.

To assess out-of-sample forecasting performance, we evaluate the posterior predictive accuracy of the VaR, ES, and joint VaR-ES forecasts using several complementary measures, including violation rates, standard VaR backtests, loss functions, joint VaR-ES scoring rules, and identification-based diagnostics.
Specifically, for VaR forecast evaluation, we consider the quantile score and propose a penalized quantile score that extends the standard quantile score by incorporating exceedance behavior. For ES evaluation, we use the evaluation metric of \citet{Embrechts2005}. For joint VaR-ES forecasts, we use established joint scoring functions, including the asymmetric Laplace (AL) log score of \citet{Taylor2019}, the Fissler-Ziegel (FZ) score of \citet{FZ2016}, and the Nolde-Ziegel (NZ) scoring function of \citet{NZ2017}. We further examine the adequacy of the joint forecast using summary measures based on identification constructed from the identification functions proposed by \citet{Dimitriadis2024}. These evaluation criteria allow us to compare competing Bayesian models from both loss-based and diagnostic perspectives.

The main contribution of this study is threefold. First, we develop a
Bayesian joint VaR-ES forecasting model based on a generalized skew
heavy-tailed distribution. We combine this distribution with a logarithmic
EGARCH-type conditional scale equation for quantile deviations and estimate
the skewness parameter directly within the Bayesian framework. This
specification provides a flexible way to capture asymmetry, heavy tails, and
time-varying tail risk in financial returns. The proposed framework includes the ALD as a special case and links skewness directly to the VaR component. Second, we evaluate the resulting forecasts using both loss-based and identification-based criteria, including a penalized quantile score and summary measures derived from the joint VaR-ES identification conditions. Third, the empirical analysis of Brent crude oil returns shows that the proposed framework provides improved lower-tail risk forecasts relative to competing specifications under different market conditions.

The remainder of the paper is organized as follows. Section~2 describes the proposed model with skew Student-\(t\) innovations. Section~3 presents the Bayesian estimation framework, including prior specifications, posterior construction, and the MCMC sampling scheme. Section~4 presents the simulation study, while Section~5 reports the empirical results for Brent crude oil futures data. Section~6 concludes with a discussion of the main findings and their implications.

\section{Models with Skew Student-$t$ Innovations}
To capture distributional asymmetry and heavy tails in financial returns, we model the innovations using a skew Student-$t$ distribution formulated as a scale mixture of normals. As shown by \citet{CJS2014}, this class includes the asymmetric Laplace distribution as a special case and allows separate control of skewness and tail thickness while maintaining a tractable likelihood for Bayesian inference.

Although the model adopts a fully parametric skew Student-$t$ specification, it admits a semi-parametric interpretation for quantile-based inference, where the primary target is the conditional quantile rather than the full return distribution. By embedding the asymmetric Laplace distribution within the more flexible skew Student-$t$ family, the proposed specification preserves robustness in quantile estimation while accommodating skewness and heavy tails under a proper likelihood. This formulation facilitates Bayesian inference and coherent forecasting of VaR and ES.

To formalize the downside tail-risk measures considered in this study, we
define the conditional VaR and ES jointly. Let $\mathcal{F}_{t-1}$ denote the information set available up to time $t-1$. For returns $r_t$, the
one-step-ahead VaR at level $\tau \in (0,1)$ is the conditional lower-tail
quantile
\begin{equation}
Q_t(\tau)
=
\inf\left\{ q : \Pr\!\left(r_t \le q \mid \mathcal{F}_{t-1}\right)
\ge \tau \right\},
\end{equation}
and the corresponding ES is
\begin{equation}\label{eq:ES}
ES_t(\tau)
=
E\!\left(r_t \mid r_t \le Q_t(\tau), \mathcal{F}_{t-1}\right).
\end{equation}

Following the generalized construction of skew distributions based on
partitioning symmetric scale mixtures of normals \citep{CJS2014}, we model
$r_t$ using a two-piece skew Student-$t$ distribution. Conditional on
$\mathcal{F}_{t-1}$, the distribution is parameterized so that
$Q_t(\tau)$ is the conditional $\tau$-quantile.

To facilitate Bayesian estimation, we introduce the latent scale variable
\begin{equation}
\lambda_t
\sim
IG\!\left(\frac{\nu}{2},\frac{\nu}{2}\right),
\quad t=2,\ldots,n.
\label{eq:skt_latent_lambda}
\end{equation}
Let $q_\tau
=
F_{\mathrm{SKt}}^{-1}(\tau;\nu,\alpha)$
denote the $\tau$th quantile of the standardized SKt distribution.
Conditional on $\lambda_t$ and $\mathcal{F}_{t-1}$, the SKt distribution
admits the following two-piece normal representation:
\begin{align}
f_{\mathrm{SKt}}\!\left(
r_t\mid Q_t(\tau),\sigma_t,\nu,\alpha
\right)
&=
2\int_0^\infty
g\!\left(
r_t\mid Q_t(\tau),\sigma_t,\alpha,\lambda_t
\right)
f_{IG}\!\left(
\lambda_t\mid\frac{\nu}{2},\frac{\nu}{2}
\right)d\lambda_t,
\label{eq:skt_mixture}
\\
g\!\left(
r_t\mid Q_t(\tau),\sigma_t,\alpha,\lambda_t
\right)
&=
\alpha
f_N\!\left(
r_t\mid
Q_t(\tau)-\sigma_tq_\tau,
\frac{\lambda_t\sigma_t^2}{4(1-\alpha)^2}
\right)
\mathbb{I}\!\left\{
r_t\leq Q_t(\tau)-\sigma_tq_\tau
\right\}
\nonumber\\
&\quad+
(1-\alpha)
f_N\!\left(
r_t\mid
Q_t(\tau)-\sigma_tq_\tau,
\frac{\lambda_t\sigma_t^2}{4\alpha^2}
\right)
\mathbb{I}\!\left\{
r_t>Q_t(\tau)-\sigma_tq_\tau
\right\}.
\label{eq:two_piece_normal}
\end{align}
Here, $f_N(x\mid\mu,v)$ denotes the normal density
with mean $\mu$ and variance $v$, and
$f_{IG}(x\mid a,b)$ denotes the inverse-gamma
density with shape $a$ and scale $b$.
The function $g(\cdot)$ is an unnormalized
two-piece normal kernel that integrates to $1/2$.
The factor $2$ in \eqref{eq:skt_mixture}
ensures that the resulting SKt density
integrates to one.
The shift by $q_\tau$ ensures that
\begin{equation}
P\{r_t\leq Q_t(\tau)\mid\mathcal{F}_{t-1}\}=\tau,
\label{eq:quantile}
\end{equation}
so that $Q_t(\tau)$ is the conditional $\tau$-quantile of $r_t$.
This hierarchical representation forms the basis for the Bayesian
estimation developed in the next section, where the latent variables
$\lambda_t$, $t=2,\ldots,n$, are sampled jointly with the unknown model
parameters.
Integrating out $\lambda_t$ yields the closed-form SKt density
\begin{equation}
\begin{aligned}
f_{\mathrm{SKt}}\!\left(
r_t \mid Q_t(\tau),\sigma_t,\nu,\alpha
\right)
&=
\frac{4\alpha(1-\alpha)C_\nu}{\sigma_t}
\\
&\quad\times
\left[
1+
\frac{
4\left[r_t-Q_t(\tau)+\sigma_t q_\tau\right]^2
\left\{\alpha-\mathbb{I}
\left[r_t\leq Q_t(\tau)-\sigma_t q_\tau\right]\right\}^2
}{
\nu\sigma_t^2
}
\right]^{-(\nu+1)/2},
\end{aligned}
\label{eq:skt_density}
\end{equation}
\[
C_\nu
=
\frac{
\Gamma\!\left((\nu+1)/2\right)
}{
\sqrt{\nu\pi}\,\Gamma(\nu/2)
},
\]
where $\sigma_t>0$ is a scale parameter, $\nu>0$ controls tail thickness,
and $\alpha\in(0,1)$ controls the asymmetry of the two-piece SKt density.
In particular, $\alpha$ determines the probability mass to the left of the
joining point $Q_t(\tau)-\sigma_tq_\tau$, whereas $\tau$ determines the
target conditional quantile $Q_t(\tau)$.

\begin{figure}[H]
    \centering
    \includegraphics[width=0.95\textwidth]{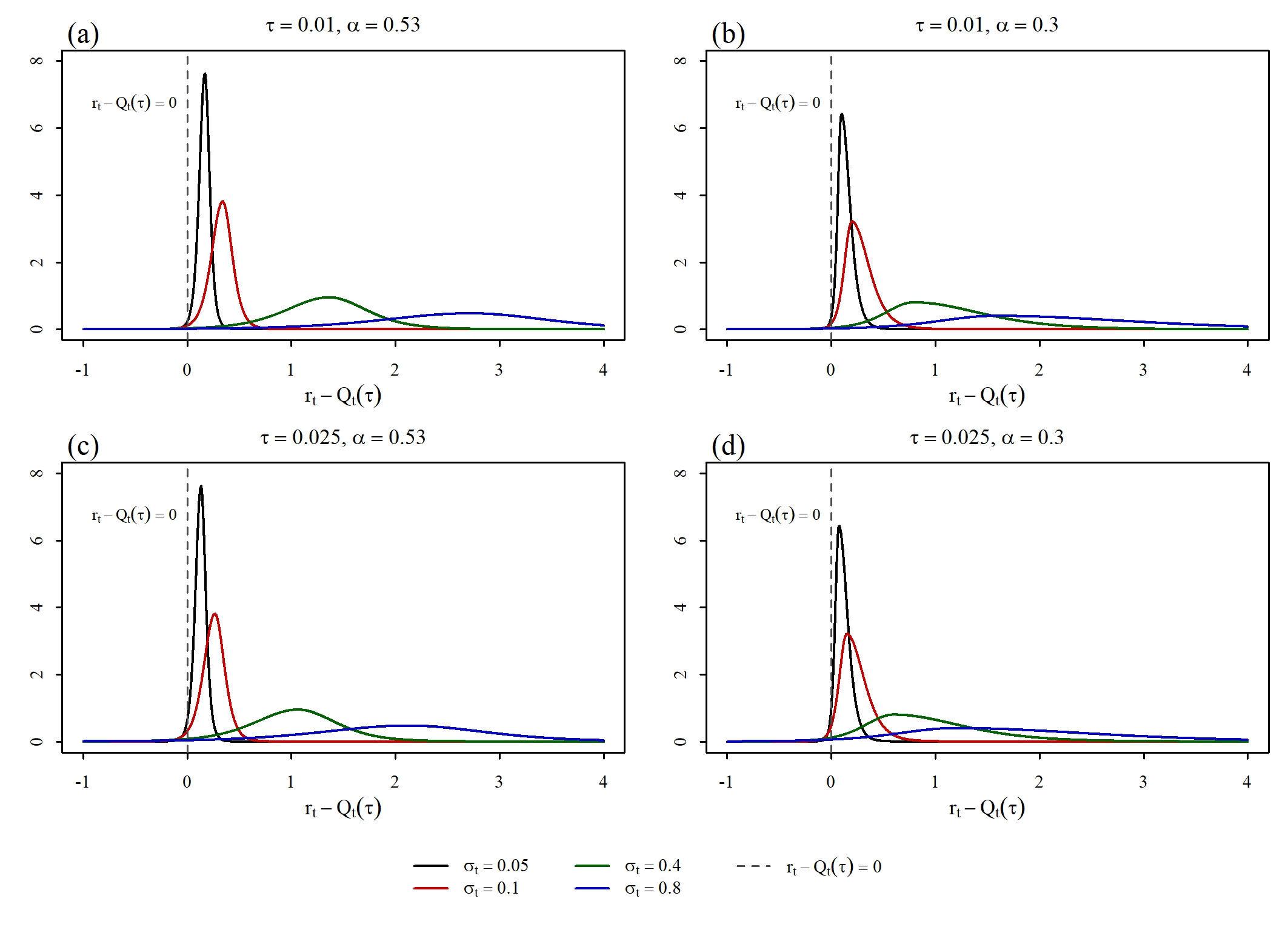}
\vspace{-0.5cm}    
\caption{\small Density of the quantile-centered return
$r_t-Q_t(\tau)$ under the SKt specification for selected values of
$\sigma_t$, $\alpha$, and $\tau$, with $\nu=6$. The dashed vertical line
at zero denotes the conditional $\tau$-quantile.}
    \label{fig:SKt_density}
\end{figure}

Figure~\ref{fig:SKt_density} illustrates the roles of $\tau$, $\alpha$, and
$\sigma_t$ through the density of $r_t-Q_t(\tau)$, with $\nu=6$.
The vertical dashed line marks $r_t-Q_t(\tau)=0$, corresponding to the
conditional $\tau$-quantile $Q_t(\tau)$. Changes in $\tau$ shift the density
relative to the conditional quantile, while $\alpha$ governs its asymmetry,
with values farther from $0.5$ producing greater asymmetry, and $\sigma_t$
controls its dispersion. The latter is directly related to the VaR--ES gap,
since ES depends on the conditional mean below $Q_t(\tau)$; greater lower-tail
dispersion therefore tends to increase the distance between VaR and ES.
Thus, the SKt specification links the ES forecast to the shape and dispersion
of the distribution below the conditional VaR.


It is important to distinguish the roles of the skewness parameter
$\alpha$ and the target quantile level $\tau$. From Equation 
\eqref{eq:two_piece_normal}, the two normal components join at
$Q_t(\tau)-\sigma_t q_\tau$. The parameter $\alpha$ determines the
probability mass to the left of this joining point and hence controls
the asymmetry of the two-piece distribution:
\[
\Pr\left\{
r_t\leq Q_t(\tau)-\sigma_t q_\tau
\mid \mathcal{F}_{t-1}
\right\}
=\alpha.
\]
By contrast, $\tau$ determines the target conditional quantile through
\[
\Pr\left\{
r_t\leq Q_t(\tau)
\mid \mathcal{F}_{t-1}
\right\}
=\tau.
\]
The parameters $\alpha$ and $\tau$ have distinct roles: $\alpha$ controls
the asymmetry of the SKt distribution, whereas $\tau$ specifies the target
conditional quantile level. In general, $\alpha$ need not equal $\tau$.
When $\alpha=\tau$, $q_\tau=0$, and the joining point coincides with
$Q_t(\tau)$. Appendix~\ref{app:quantile} provides the derivation.

The skewness parameter in the proposed SKt distribution differs from that
in \citet{Hansen1994}. In our specification, $\alpha\in(0,1)$ determines
the probability mass to the left of the joining point
$Q_t(\tau)-\sigma_tq_\tau$ and controls the relative scaling of the two
sides of the distribution. Thus, $\alpha$ directly governs the asymmetry
of the two-piece SKt density. In contrast, Hansen's skewed $t$
distribution introduces asymmetry through a shape parameter
$\eta\in(-1,1)$ that modifies the scaling and location of the density.
Although the transformation $\alpha={(1+\eta)}/{2}$
maps the parameter ranges from $(-1,1)$ to $(0,1)$, it does not imply
that the two skewness parameters have the same interpretation or generate
the same skewed-$t$ distribution.

We consider the following dynamic specification for the conditional quantile
and conditional volatility:
\begin{align}
Q_t(\tau)
&=\phi_0
+\phi_1 Q_{t-1}(\tau)
+\beta_1 R_{t-1}
+\beta_2 |r_{t-1}|
\mathbb{I}\{r_{t-1}<0\},
\label{eq:dynamic_VaR}
\\[4pt]
\log \sigma_t^{2}
&=
\omega
+\gamma_1 \log \sigma_{t-1}^{2}
+\gamma_2 |z_{t-1}|
+\gamma_3 z_{t-1}
\mathbb{I}\!\left\{r_{t-1}\le Q_{t-1}(\tau)\right\}.
\label{eq:EGARCH}
\end{align}

where
\begin{equation*}
z_{t-1}
=
\frac{r_{t-1}-Q_{t-1}(\tau)}
{\sigma_{t-1}}.
\end{equation*}
and \(R_t\) denotes the high-low range. The intercept $\phi_0$ and the persistence parameter $\phi_1$ jointly determine the level of the quantile process; in the absence of covariate effects, the implied long-run quantile level is $\mu=\phi_0/(1-\phi_1)$. 
The parameter \(\phi_1\) governs persistence in the conditional quantile process,
\(\beta_1\) measures the contribution of the high-low range to tail risk, and
\(\beta_2\) captures the effect of past negative returns.

For the volatility dynamics, \(\gamma_1\) measures persistence,
\(\gamma_2\) captures the magnitude effect of standardized deviations from
the conditional quantile, and \(\gamma_3\) allows the volatility response to
differ when the lagged return falls below \(Q_{t-1}(\tau)\). The logarithmic
formulation ensures positivity of \(\sigma_t^2\) without imposing positivity
constraints on the dynamic coefficients.

We index the specification by the prespecified risk level $\tau$. For each
fixed $\tau$, $Q_t(\tau)$ represents the corresponding conditional
$\tau$-quantile, and the model parameters are estimated specifically for
that risk level. The model recursion then determines the time evolution of
$Q_t(\tau)$, which enters the volatility dynamics as a risk-specific state
variable. Accordingly, different values of $\tau$ generally lead to
different parameter estimates and different conditional tail-risk dynamics.
The proposed model should therefore be interpreted as a risk-specific
conditional model, analogous to quantile regression models indexed by the
target quantile, rather than as a single structural return model that is
invariant to the choice of $\tau$.

The conditional VaR follows the dynamic quantile recursion in
Equation~\eqref{eq:dynamic_VaR}, while Equation~\eqref{eq:EGARCH} governs the
log-volatility dynamics. Together, these equations imply the
one-step-ahead predictive return
\begin{equation}
r_{n+1}
=
Q_{n+1}(\tau)
+
\sigma_{n+1}\xi_{n+1},
\quad
\xi_{n+1}
=
z_{n+1}-q_\tau,
\quad
z_{n+1}\sim \mathrm{SKt}(0,1,\nu,\alpha).
\end{equation}
where \(\alpha\) controls skewness and \(\nu\) controls tail thickness.
This representation centers the one-step-ahead predictive return around the
conditional quantile \(Q_{n+1}(\tau)\), while \(\sigma_{n+1}\) captures the
time-varying scale of deviations from this quantile.
We define the corresponding conditional ES in Equation~\eqref{eq:ES} and
evaluate it numerically from the predictive distribution implied by the SKt
innovation.

In contrast to conventional GARCH models with skew Student-$t$ innovations,
the distribution-linked specification targets the tail behavior directly
by modeling the conditional quantile $Q_t$. Under correct model
specification, this formulation satisfies the VaR calibration condition,
so that the violation probability equals the nominal level $\tau$.
As a result, tail risk estimation is not driven by the fit to the center
of the return distribution, as is often the case in location-scale
models. This feature is particularly relevant for regulatory risk
measurement under the Basel framework, where accurate control of VaR
exception rates is a key requirement.

An attractive feature of the proposed specification is the coherent
linkage between VaR and ES. Since both quantities are derived from the
same conditional distribution, changes in the conditional quantile $Q_t$
are consistently reflected in ES, while the scale parameter $\sigma_t$
governs the magnitude of tail losses. In particular, heavier tails or
stronger left skewness, as captured by the shape parameters $(\nu,\alpha)$,
lead to more negative ES values for a given $Q_t$ and $\sigma_t$,
resulting in a more conservative assessment of extreme downside risk.

\section{Bayesian approach}

Let
\(\utwi{\theta}=(\utwi{\beta}',\utwi{\gamma}',\nu,\alpha)'\)
denote the vector of unknown parameters, where
\(\utwi{\beta}=(\phi_0,\phi_1,\beta_1,\beta_2)'\) governs the conditional
quantile recursion and
\(\utwi{\gamma}=(\omega,\gamma_1,\gamma_2,\gamma_3)'\) characterizes the
log-volatility dynamics.

From Equations~(\ref{eq:skt_mixture}) and (\ref{eq:two_piece_normal}),
the conditional density of $r_t$ given $\lambda_t$ is
\[
f(r_t\mid\lambda_t,Q_t(\tau),\sigma_t,\alpha,\mathcal{F}_{t-1})
=
2g(r_t\mid Q_t(\tau),\sigma_t,\alpha,\lambda_t).
\]
Hence, the joint conditional density of $(r_t,\lambda_t)$ is 
\begin{equation}
f(r_t,\lambda_t
\mid \mathcal{F}_{t-1},\utwi{\theta})
=
f(r_t
\mid
\lambda_t,Q_t(\tau),\sigma_t,\alpha,\mathcal{F}_{t-1})
\,p(\lambda_t\mid\nu).
\label{eq:joint_density}
\end{equation}

Let $\utwi{r}=(r_2,\ldots,r_n)'$ and $\utwi{\lambda}=(\lambda_2,\ldots,\lambda_n)'$.
Conditional on the initial observation $r_1$, the complete-data likelihood is
\begin{equation}
L_c(\utwi{\theta}
\mid \utwi{r},\utwi{\lambda},r_1)
=
\prod_{t=2}^{n}
f(r_t
\mid
\lambda_t,Q_t(\tau),\sigma_t,\alpha,\mathcal{F}_{t-1})
\,p(\lambda_t\mid\nu).
\label{eq:complete_likelihood}
\end{equation}

Integrating out the latent scale variables gives the observed-data
likelihood
\begin{equation}
L(\utwi{\theta}\mid\utwi{r},r_1)
=
\prod_{t=2}^{n}
\int_{0}^{\infty}
f(r_t
\mid
\lambda_t,Q_t(\tau),\sigma_t,\alpha,\mathcal{F}_{t-1})
\,p(\lambda_t\mid\nu)
\,d\lambda_t.
\label{eq:likelihood}
\end{equation}

 We assign a truncated multivariate normal prior to
$\utwi{\beta}$,
\[
\utwi{\beta}
\sim
\mathrm{TN}_4(\utwi{\mu},\utwi{\Sigma};A_1),
\]
where $\mathrm{TN}_4(\utwi{\mu},\utwi{\Sigma};A_1)$ denotes a four-dimensional
normal distribution with mean vector $\utwi{\mu}$ and covariance matrix
$\utwi{\Sigma}$, truncated to the admissible region
\[
A_1=\left\{\,\phi_0<0,\ -1<\phi_1<1,\ \beta_1\le 0,\ \beta_2\le 0\,\right\}.
\]
The restriction $\phi_0<0$ supports a negative lower-tail quantile, while
$|\phi_1|<1$ controls the persistence of the quantile recursion and prevents
explosive behavior.
The coefficient $\beta_1$
measures the effect of the lagged range $R_{t-1}$ on the conditional quantile,
and $\beta_2$ captures the additional impact of past negative returns through
$|r_{t-1}|\mathbb{I}\{r_{t-1}<0\}$. Imposing $\beta_1\le 0$ and $\beta_2\le 0$
ensures that increased range-based variability and larger negative returns
shift the conditional quantile downward.

Next, let the parameter vector
\(\utwi{\gamma}=(\omega,\gamma_1,\gamma_2,\gamma_3)'\)
for the conditional volatility equation satisfy
\[
\utwi{\gamma}
\sim
\mathrm{TN}_4\!\left(\mathbf{0},\,\utwi{\Sigma}_{\gamma};\,A_2\right),
\quad
\utwi{\Sigma}_{\gamma}
=
\mathrm{diag}\!\left(
\sigma_\omega^2,\,
\sigma_{\gamma_1}^2,\,
\sigma_{\gamma_2}^2,\,
\sigma_{\gamma_3}^2
\right),
\]
where the admissible region is
\[
A_2=\left\{\,|\gamma_1|<1,\ \gamma_2>0\,\right\}.
\]
The restriction \(|\gamma_1|<1\) controls the persistence of the log-variance dynamics and prevents explosive behavior, while \(\gamma_2>0\) ensures that larger standardized deviations from the VaR threshold increase future conditional volatility. No truncation is imposed on \(\gamma_3\), allowing the data to determine both the sign and magnitude of the asymmetry effect.


We assign a uniform prior to the skewness parameter $\alpha$,
\[
\alpha \sim \mathcal{U}(0,\ 1).
\]
Finally, the degrees of freedom parameter \(\nu\) is reparameterized as
\(\nu = 1/\nu^{*}\), with prior
\[
\nu^{*} \sim \mathcal{U}(0.02,0.25),
\]
which ensures the existence of the first four moments while allowing sufficiently heavy tails.
Assuming prior independence among the parameter blocks, the joint prior is
\begin{equation}
\pi(\utwi{\theta})
=
\pi(\utwi{\beta})
\pi(\utwi{\gamma})
\pi(\nu)
\pi(\alpha).
\label{eq:joint_prior}
\end{equation}

The posterior density is therefore
\begin{equation}
\pi(\utwi{\theta},\utwi{\lambda}\mid\utwi{r})
\propto
L_c(\utwi{\theta}\mid\utwi{r},\utwi{\lambda})
\pi(\utwi{\theta}),
\label{eq:posterior}
\end{equation}
which forms the basis of the Bayesian estimation procedure described below.

Based on the posterior distribution of the model parameters, one-step-ahead
ES is obtained via a posterior predictive simulation
procedure. This approach exploits the full predictive distribution implied
by the skew Student-$t$ specification and naturally incorporates parameter
uncertainty.

Specifically, let $\utwi{\theta}^{[j]}$, $j = M+1,\ldots,N$, denote the retained posterior draws after burn-in $M$ from a total of $N$ iterations, where $\utwi{\theta}^{[j]}$ collects the dynamic quantile parameters, volatility parameters, and the shape parameters $(\nu,\alpha)$. For each posterior draw, the one-step-ahead conditional quantile $Q_{n+1}^{[j]}$ and conditional scale $\sigma_{n+1}^{[j]}$ are first updated using the observed information set $\mathcal{F}_n$.
\begin{enumerate}

\item[(i)] Posterior predictive simulation.
For each $j=M+1,\ldots,N$, generate
\[
\begin{aligned}
Z_{n+1}^{[j]}
&\sim \mathrm{SKt}(0,1,\nu^{[j]},\alpha^{[j]}),\\
q_\tau^{[j]}
&=F_{\mathrm{SKt}}^{-1}(\tau;\nu^{[j]},\alpha^{[j]}),
\: \:
\xi_{n+1}^{[j]}=Z_{n+1}^{[j]}-q_\tau^{[j]}.
\end{aligned}
\]

Here, $\mathrm{SKt}(0,1,\nu,\alpha)$ denotes the
skew-$t$ distribution with location zero, unit scale,
degrees of freedom $\nu$, and asymmetry parameter $\alpha$.
Since $q_\tau^{[j]}$ is the corresponding $\tau$-quantile,
the centered innovation satisfies
\[
P\left(\xi_{n+1}^{[j]}\leq 0\right)=\tau.
\]

We then generate the one-step-ahead predictive return as
\[
r_{n+1}^{[j]}
=Q_{n+1}^{[j]}(\tau)
+\sigma_{n+1}^{[j]}\xi_{n+1}^{[j]}.
\]

\item[(ii)] {Predictive VaR estimation.}
The one-step-ahead Value-at-Risk at level $\tau$ is obtained from
Equation~(\ref{eq:dynamic_VaR}). Specifically, for each retained posterior
draw $j=M+1,\ldots,N$,
\begin{eqnarray*}
Q_{n+1}^{[j]}(\tau)
&=&\phi_0^{[j]}
+
\phi_1^{[j]} Q_n^{[j]}(\tau)
+
\beta_1^{[j]} R_n
+
\beta_2^{[j]} |r_n|
\mathbb{I}(r_n<0).
\end{eqnarray*}
The posterior estimate of the one-step-ahead VaR is
\begin{equation}
\widehat{Q}_{n+1}(\tau)
=
\frac{1}{N-M}
\sum_{j=M+1}^{N}
Q_{n+1}^{[j]}(\tau).
\label{eq:VaR_post}
\end{equation}

\item[(iii)] {Expected shortfall estimation.}
Using the retained posterior predictive draws
$\{r_{n+1}^{[j]}\}_{j=M+1}^{N}$, the one-step-ahead expected shortfall
at level $\tau$ is estimated by averaging the predictive returns that
fall below the corresponding VaR forecast:
\begin{equation}
\widehat{ES}_{n+1}(\tau)
=
\frac{
\sum_{j=M+1}^{N}
r_{n+1}^{[j]}
\mathbb{I}
\left(
r_{n+1}^{[j]}
\leq
\widehat{Q}_{n+1}(\tau)
\right)
}{
\sum_{j=M+1}^{N}
\mathbb{I}
\left(
r_{n+1}^{[j]}
\leq
\widehat{Q}_{n+1}(\tau)
\right)
}.
\label{eq:ES_post}
\end{equation}

\end{enumerate}




This posterior predictive estimator provides a simulation-based
approximation to $\mathbb{E}[r_{n+1} \mid r_{n+1}<Q_{n+1},\mathcal{F}_n]$.
By integrating over the posterior distribution of $\utwi{\theta}$, the
procedure accounts for both conditional return uncertainty and parameter
uncertainty, yielding coherent and robust ES forecasts.

\subsection{Scoring Rules and Backtests for Evaluating VaR and ES Forecasts}

We evaluate the out-of-sample performance of the VaR and ES forecasts using
a set of complementary criteria. These criteria include violation rates, 
standard VaR backtests, loss functions for VaR and ES, strictly consistent 
joint VaR-ES scoring rules, and identification-based diagnostics. Together, 
they assess coverage accuracy, tail-loss performance, and joint VaR-ES 
calibration.

To assess the performance of the VaR forecasts, we first report the
violation rate, defined as the proportion of out-of-sample observations for
which the return falls below the corresponding VaR forecast
\citep{RES2023}. A well-calibrated VaR forecast should yield a violation rate
close to the nominal risk level \(\tau\).

We also consider the unconditional coverage test of \citet{Kupiec1995}, the conditional coverage test of \citet{Christoffersen1998}, and
the dynamic quantile test of \citet{JBES2004}. Although these tests
are frequentist diagnostics, they are widely used to assess the empirical
adequacy of VaR forecasts. We therefore use them only as out-of-sample
evaluation tools, while the estimation and forecasting procedure remains
Bayesian. We further evaluate VaR accuracy using scoring
rules. For this purpose, we consider the quantile score (QS) and the penalized
quantile score (PQS), where the latter incorporates deviations between the
empirical and nominal violation rates.

After evaluating VaR forecasts, we turn to the joint evaluation of VaR and ES forecasts. We evaluate joint VaR-ES forecasts using the AL \citep{Taylor2019}, FZ \citep{FZ2016}, and NZ \citep{NZ2017} scores. In addition, we assess forecast adequacy using the identification functions of \citet{Dimitriadis2024} and the associated scalar summary measures, which quantify deviations from the joint identification conditions. Finally, we conduct supplementary forecast comparisons using the Diebold-Mariano (DM) statistics \citep{DieboldMariano1995} based on FZ score differentials.

\subsubsection*{Quantile score for VaR}

Let $\{r_t\}_{t=n+1}^{n+m}$ denote the out-of-sample returns and let $\{Q_t(\tau)\}_{t=n+1}^{n+m}$ denote the one-step-ahead forecasts of the $\tau$-level Value at Risk. The standard quantile score is
\begin{equation}
\label{eq:QS_def}
QS
=
\sum_{t=n+1}^{n+m}
\bigl(\tau - \mathbb{I}(r_t < Q_t(\tau))\bigr)
\bigl(r_t - Q_t(\tau)\bigr),
\end{equation}
where $\mathbb{I}(\cdot)$ denotes the indicator function. Smaller values of $QS$ indicate better predictive performance.

Although \(QS\) evaluates the accuracy of the VaR forecasts, it does not
explicitly penalize deviations of the empirical violation rate from the
target level \(\tau\). To incorporate this calibration information, we define
the empirical violation rate and the penalized quantile score as
\begin{align}
\hat p
&=
\frac{1}{m}
\sum_{t=n+1}^{n+m}
\mathbb{I}\!\left(r_t<Q_t(\tau)\right),
\label{eq:viol_rate}
\\[4pt]
PQS_{\lambda}
&=
QS
+
\lambda m
\left|\hat p-\tau\right|,
\quad \lambda \ge 0.
\label{eq:PQS_def}
\end{align}
Here, \(\hat p\) measures the empirical VaR violation rate, while
\(\lambda\) controls the strength of the calibration penalty. The term
\(\lambda m |\hat p-\tau|\) penalizes deviations of the empirical violation
rate from the nominal level \(\tau\), which the standard quantile score does
not directly control. This idea is similar to VaR backtesting procedures such
as the unconditional coverage test of \citet{Kupiec1995}. The resulting
\(PQS_{\lambda}\) therefore combines forecast accuracy with violation-rate
calibration in a simple unified criterion. In the empirical analysis, we
consider \(\lambda \in \{0,0.5,1,2\}\) to assess the sensitivity of model
rankings to the penalty weight.

To evaluate ES forecasts, we employ the ES evaluation measure of
\citet{Embrechts2005}. Let
\(\delta_t(\tau)=r_t-ES_t\). The measure averages absolute deviations based
on VaR violation days and on the lower \(\tau\)-tail of
\(\delta_t(\tau)\). Smaller values indicate better ES forecasting performance
and more accurate characterization of left-tail risk.

To assess the joint adequacy of the forecasts, we employ identification functions derived from the strictly consistent evaluation framework for VaR-ES. Under correct specification, these functions have zero expectation. Specifically, we consider the identification functions proposed by \citet{Dimitriadis2024}.
\begin{equation}
\mathbf{V}_{\mathrm{I}}(r_t, Q_t, ES_t)
=
\begin{pmatrix}
\mathbb{I}\left(r_t \le Q_t(\tau)\right) - \tau \\
ES_t - \dfrac{r_t \, \mathbb{I}\left(r_t \le Q_t(\tau)\right)}{\tau}
\end{pmatrix},
\label{eq:VI}
\end{equation}

\begin{equation}
\mathbf{V}_{\mathrm{II}}(r_t, Q_t, ES_t)
=
\begin{pmatrix}
\mathbb{I}\left(r_t \le Q_t(\tau)\right) - \tau \\
ES_t - Q_t(\tau)
+ \dfrac{(Q_t(\tau) - r_t)\,
\mathbb{I}\left(r_t \le Q_t(\tau)\right)}{\tau}
\end{pmatrix}.
\label{eq:VII}
\end{equation}
In the empirical evaluation, we use the predictive VaR and ES estimates defined in Equations~\eqref{eq:VaR_post} and \eqref{eq:ES_post}, respectively, when computing the evaluation measures in Equations~\eqref{eq:QS_def}--\eqref{eq:VII}.
Let
\begin{equation}
\begin{aligned}
\bar{\mathbf{V}}_{k}
&=
\frac{1}{m}
\sum_{t=n+1}^{n+m}
\mathbf{V}_{k}(r_t,Q_t,ES_t),
\\
D_k
&=
\left(
\bar V_{k,1}^{\,2}
+
\bar V_{k,2}^{\,2}
\right)^{1/2},
\:\:
k\in\{\mathrm{I},\mathrm{II}\},
\end{aligned}
\label{eq:Vbar}
\end{equation}
where $\bar{\mathbf V}_k$ denotes the sample mean of the identification
function over the out-of-sample period, and $\bar V_{k,1}$ and
$\bar V_{k,2}$ denote its VaR and ES components, respectively.
Smaller values of $D_k$ indicate that both identification components are
closer to zero, suggesting improved joint calibration of the VaR and ES
forecasts. Therefore, $D_k$ provides a convenient scalar summary for
comparing the overall forecasting performance of competing models under
each identification function.

\subsubsection*{Joint VaR-ES scoring rules}

The AL log score, FZ score, and NZ score are defined as follows, where smaller values indicate better joint forecasting performance:
\begin{align}
S_{t,AL}
&=
-\log\!\left(\frac{\tau-1}{ES_t}\right)
-
\frac{
\left(\tau-\mathbb{I}(r_t<Q_t(\tau))\right)
\left(r_t-Q_t(\tau)\right)
}
{\tau ES_t},
\label{eq:AL_score}
\\
S_{t,FZ}
&=
\frac{
\mathbb{I}(r_t<Q_t(\tau))
\left(r_t-Q_t(\tau)\right)
}
{\tau ES_t}
+
\frac{Q_t(\tau)}{ES_t}
+
\log(-ES_t)-1,
\label{eq:FZ_score}
\\
S_{t,NZ}
&=
\frac{1}{2}
(-ES_t)^{-1/2}
\left[
ES_t-Q_t(\tau)
+
\frac{
\mathbb{I}(r_t<Q_t(\tau))
\left(Q_t(\tau)-r_t\right)
}{\tau}
\right]
+
(-ES_t)^{1/2}.
\label{eq:NZ_score}
\end{align}
We also use the predictive VaR and ES estimates defined in Equations~\eqref{eq:VaR_post} and \eqref{eq:ES_post}, respectively, when computing the evaluation measures in Equations~\eqref{eq:AL_score}--\eqref{eq:NZ_score}.

To provide a supplementary assessment of relative predictive accuracy, we report DM statistics and DM statistics
with Newey-West standard errors \citep{NeweyWest1987IER}, using the FZ score as the loss function. For two competing models \(i\) and \(j\), let
\begin{eqnarray*}
d_t = S_{t,\mathrm{FZ}}^{(i)} - S_{t,\mathrm{FZ}}^{(j)},
\quad t=1,\ldots,T,    
\end{eqnarray*}
denote the score differential. Since the loss differentials may exhibit
serial dependence, we estimate the variance of \(\bar d\) using the
Newey-West heteroskedasticity and autocorrelation consistent estimator.
The adjusted statistic is
\[
DM_{\mathrm{NW}}
=
\frac{\bar d}
{\sqrt{\widehat{\mathrm{Var}}_{\mathrm{NW}}(\bar d)}}.
\]
A negative value of \(DM_{\mathrm{NW}}\) indicates that model \(i\) has a
lower average FZ score than model \(j\). This comparison is used only as a supplementary frequentist diagnostic, while the estimation and posterior predictive analysis remain fully Bayesian.

\section{Simulation study}

To evaluate the finite-sample performance and numerical stability of the
proposed Bayesian model with SKt innovations, we conduct a Monte Carlo study
based on repeated estimation and one-step-ahead forecasting.
The initial values are set to $Q_1(\tau)=\phi_0/(1-\phi_1)$ and
$\sigma_1^2=\exp\{\omega/(1-\gamma_1)\}$. Given $Q_t(\tau)$ and
$\sigma_t$, the return $r_t$ is generated from the SKt distribution
through its two-piece scale-mixture representation. Specifically, for
each $t=1,\ldots,n$, we generate
\[
\lambda_t\sim IG\!\left(\frac{\nu}{2},\frac{\nu}{2}\right),
\quad
\lambda_t=\frac{\nu}{\chi_{\nu,t}^2},
\]
where $\chi_{\nu,t}^2$ denotes a chi-squared random variable with $\nu$
degrees of freedom. We also generate
\[
S_t\sim U(0,1),
\quad
U_t=|V_t|,
\quad
V_t\sim N(0,1).
\]
The return is then generated as
\[
r_t=
\begin{cases}
Q_t(\tau)-\sigma_tq_\tau
-\dfrac{\sqrt{\lambda_t}\sigma_t}{2(1-\alpha)}U_t,
& S_t\leq\alpha, \\[3mm]
Q_t(\tau)-\sigma_tq_\tau
+\dfrac{\sqrt{\lambda_t}\sigma_t}{2\alpha}U_t,
& S_t>\alpha.
\end{cases}
\]

This construction makes \(Q_t(\tau)\) the conditional \(\tau\)-level VaR center of the simulated distribution and allows \(\alpha\) to control the relative probability and scale of the two tails. The tail probability is fixed at \(\tau=0.01\). The MCMC sampler runs for 30,000 iterations, with the first 10,000 discarded
as burn-in. The remaining draws are thinned by retaining every fourth
iteration, resulting in 5,000 posterior draws for inference.
Before conducting the large-scale simulation study, we first perform MCMC
diagnostic checks, including trace plots and autocorrelation function plots,
to assess the mixing behavior and convergence of the posterior draws.
The simulation is repeated 200 times for each design.

We consider two simulation designs that differ in their
quantile persistence and innovation asymmetry.
The true parameter values are specified as
\[
\begin{array}{c|cccccccccc}
\hline
\text{Design} & \phi_0 & \phi_1 & \beta_1 & \beta_2 & \omega
& \gamma_1 & \gamma_2 & \gamma_3 & \nu & \alpha \\
\hline
\mathrm{M1} & -1.20 & 0.73 & -0.012 & -0.040 & 0.60
& 0.30 & 0.03 & -0.20 & 6.5 & 0.55 \\
\mathrm{M2} & -1.30 & 0.60 & -0.015 & -0.040 & 0.50
& 0.30 & 0.03 & -0.30 & 6.5 & 0.50 \\
\hline
\end{array}
\]
The corresponding baseline long-run quantile levels,
$\mu=\phi_0/(1-\phi_1)$, are $-4.44$ and $-3.25$
for M1 and M2, respectively.
We choose negative values of $\gamma_3$ to reflect the
empirical pattern observed in the Brent futures application,
as discussed in Section~\ref{sec:empirical}.
For each design, we compute the true ES associated with
the simulated VaR as
\[
ES_t(\tau)
=
Q_t(\tau)
+
\sigma_t e_{\mathrm{SKt}}(\nu,\alpha,\tau),
\]
\[
\mbox{where }\quad e_{\mathrm{SKt}}(\nu,\alpha,\tau)
=
E\{\xi \mid \xi \le \xi_\tau\},
\quad
\xi\sim \mathrm{SKt}(0,1,\nu,\alpha),
\]
and \(\xi_\tau\) denotes the \(\tau\)-level quantile of the standardized SKt
distribution.

Tables~\ref{tab:skt_sim} and~\ref{tab:skt_sim2} report the simulation results for the SKt model under designs M1 and M2, respectively, based on 200 replications with sample size $n=2000$ and $\tau=1\%$. Overall, the posterior means and medians are close to the true parameter values under both designs, indicating satisfactory finite-sample estimation performance. Most parameters are estimated with good accuracy, while $\gamma_3$ and $\nu$ exhibit slightly larger deviations from their true values. Nevertheless, the estimation performance of these two parameters remains satisfactory under both designs.
The implied long-run quantile level is also well recovered: the averages of the posterior means of $\mu = \phi_0/(1 - \phi_1)$ are -4.357 and -3.185, compared with the true values -4.444 and -3.250.
The skewness parameter $\alpha$ is estimated particularly well, with posterior means of $0.544$ and $0.497$ under M1 and M2, respectively, compared with the corresponding true values of $0.55$ and $0.50$.

The one-step-ahead tail-risk forecasts also show generally satisfactory performance under both designs. VaR forecasts are more accurate than ES forecasts, as reflected by their lower MSE and MAPE values. The relatively larger errors for ES are consistent with the greater difficulty of estimating tail expectations beyond the VaR threshold. Even so, the ES forecasts remain reasonably accurate, with MAPEs ranging from approximately $4.5\%$ to $5.2\%$ across the two designs. In sum, the simulation results suggest that the proposed procedure performs reasonably well in finite samples, with stronger forecasting accuracy for VaR than for ES at the $1\%$ risk level.

\linespread{1.2}
{\cb{
\begin{table}[H]
\centering
\small
\begin{threeparttable}
\caption{Estimation results from the SKt model (design M1: $\alpha=0.55$, $\phi_1=0.73$, $\tau=1\%$) based on 200 replications with sample size $n=2000$.}
\label{tab:skt_sim}
\begin{tabular}{crrrrrr}
\toprule
Parameter & True & Mean & Median & Std. Dev. & 2.5\% & 97.5\% \\
\midrule
$\phi_0$   & $-1.200$ & $-1.2420$ & $-1.2416$ & $0.1561$ & $-1.5470$ & $-0.9364$ \\
$\phi_1$   & $0.730$  & $0.7140$  & $0.7143$  & $0.0371$ & $0.6410$  & $0.7858$ \\
$\beta_1$  & $-0.012$ & $-0.0139$ & $-0.0136$ & $0.0051$ & $-0.0246$ & $-0.0048$ \\
$\beta_2$  & $-0.040$ & $-0.0457$ & $-0.0444$ & $0.0203$ & $-0.0883$ & $-0.0106$ \\
$\omega$   & $0.600$  & $0.6074$  & $0.6060$  & $0.0972$ & $0.4206$  & $0.8011$ \\
$\gamma_1$ & $0.300$  & $0.3064$  & $0.3066$  & $0.0916$ & $0.1257$  & $0.4852$ \\
$\gamma_2$ & $0.030$  & $0.0278$  & $0.0278$  & $0.0057$ & $0.0165$  & $0.0391$ \\
$\gamma_3$ & $-0.200$ & $-0.1558$ & $-0.1545$ & $0.0773$ & $-0.3112$ & $-0.0074$ \\
$\nu$      & $6.500$  & $6.9458$  & $6.8522$  & $0.8632$ & $5.5283$  & $8.9112$ \\
$\alpha$   & $0.550$  & $0.5442$  & $0.5443$  & $0.0144$ & $0.5159$  & $0.5722$ \\
\midrule
\multicolumn{1}{l}{Forecast} &  Measure
& \multicolumn{1}{c}{Mean}
& \multicolumn{1}{c}{Median}
& \multicolumn{3}{c}{} \\
\midrule
\multicolumn{1}{c}{VaR} & MSE  & 0.0451 & 0.0456 \\
\multicolumn{1}{c}{VaR} & MAPE & 3.5933\% & 3.6179\% \\ [1.2ex]
\multicolumn{1}{c}{ES}  & MSE  & 0.1252 & 0.1270 \\
\multicolumn{1}{c}{ES}  & MAPE & 4.5463\% & 4.5787\% \\
\bottomrule
\end{tabular}
\end{threeparttable}
\end{table}

\begin{table}[H]
\centering
\small
\begin{threeparttable}
\caption{Estimation results from the SKt model (design M2: $\alpha=0.50$, $\phi_1=0.60$, $\tau=1\%$) based on 200 replications with sample size $n=2000$.}
\label{tab:skt_sim2}
\begin{tabular}{crrrrrr}
\toprule
Parameter & True & Mean & Median & Std. Dev. & 2.5\% & 97.5\% \\
\midrule
$\phi_0$   & $-1.300$ & $-1.3327$ & $-1.3328$ & $0.1833$ & $-1.6941$ & $-0.9736$ \\
$\phi_1$   & $0.600$  & $0.5796$  & $0.5801$  & $0.0597$ & $0.4605$  & $0.6956$ \\
$\beta_1$  & $-0.015$ & $-0.0163$ & $-0.0160$ & $0.0065$ & $-0.0300$ & $-0.0049$ \\
$\beta_2$  & $-0.040$ & $-0.0572$ & $-0.0550$ & $0.0289$ & $-0.1192$ & $-0.0093$ \\
$\omega$   & $0.500$  & $0.4958$  & $0.4944$  & $0.0866$ & $0.3298$  & $0.6692$ \\
$\gamma_1$ & $0.300$  & $0.3180$  & $0.3183$  & $0.0945$ & $0.1319$  & $0.5024$ \\
$\gamma_2$ & $0.030$  & $0.0281$  & $0.0280$  & $0.0061$ & $0.0161$  & $0.0400$ \\
$\gamma_3$ & $-0.300$ & $-0.2199$ & $-0.2192$ & $0.0887$ & $-0.3964$ & $-0.0476$ \\
$\nu$      & $6.500$  & $7.0127$  & $6.9161$  & $0.8847$ & $5.5641$  & $9.0302$ \\
$\alpha$   & $0.500$  & $0.4972$  & $0.4972$  & $0.0144$ & $0.4689$  & $0.5254$ \\
\midrule
\multicolumn{1}{l}{Forecast} &  Measure
& \multicolumn{1}{c}{Mean}
& \multicolumn{1}{c}{Median}
& \multicolumn{3}{c}{} \\
\midrule
\multicolumn{1}{c}{VaR} & MSE  & 0.0331 & 0.0337 \\
\multicolumn{1}{c}{VaR} & MAPE & 4.3638\% & 4.4114\% \\ [1.2ex]
\multicolumn{1}{c}{ES}  & MSE  & 0.0882 & 0.0903 \\
\multicolumn{1}{c}{ES}  & MAPE & 5.1469\% & 5.2230\% \\
\bottomrule
\end{tabular}
\end{threeparttable}
\end{table}
}}

\linespread{1.5}

\section{Empirical Study}\label{sec:empirical}

This section evaluates the proposed model using daily Brent crude oil futures
returns and compares its forecasting performance with several benchmark
VaR-ES models. The price data are obtained from Yahoo Finance and converted
into log returns for the empirical analysis.

\subsection{Data and competing models}

Brent crude oil futures serve as a widely recognized global benchmark for crude
oil pricing and play a central role in both energy and financial markets. The
futures market captures fluctuations in macroeconomic activity, energy demand,
and geopolitical tensions, which give rise to pronounced volatility clustering,
heavy tails, and asymmetric responses to shocks. Extreme events, particularly
the COVID-19 pandemic and subsequent geopolitical uncertainty, provide a
challenging environment for evaluating tail-risk models. 
Therefore, Brent crude oil futures offer a meaningful and challenging testbed for assessing the robustness of VaR and ES models. The interpretation of VaR depends on the selected tail probability \(\tau\). 
This study focuses on the lower-tail risk levels \(\tau=1\%\) and
\(\tau=2.5\%\). Because the model is indexed by \(\tau\), the parameter
estimates at these two risk levels correspond to different risk-specific
conditional models. VaR identifies the tail-risk threshold but does not
describe the magnitude of losses beyond it. This limitation motivates the
joint consideration of VaR and ES.

We analyze daily data from January 2016 to December 2023, with particular
emphasis on the extreme market conditions associated with the COVID-19
pandemic. The sample is divided into two subperiods. The in-sample period,
from January 2016 to December 2019, is used for model estimation, while the
out-of-sample period, from January 2020 to December 2023, is reserved for
forecast evaluation. During the out-of-sample period, we use a rolling-window
approach to generate one-step-ahead VaR and ES forecasts, updating the
estimation window by one observation at each forecast origin. The latter
period is deliberately chosen because it encompasses the severe market
turbulence induced by the COVID-19 crisis. 
The daily return is defined as
\begin{eqnarray*}
r_t = \log\!\left(\frac{C_t}{C_{t-1}}\right)\times 100,
\end{eqnarray*}
where \(C_t\) denotes the closing price on day \(t\). This log-difference formulation expresses returns in percentage terms and preserves time additivity.
In addition to daily returns, we incorporate the intraday price range as an explanatory variable to enhance tail-risk forecasting. The range-based measure is defined as
\[
R_t = \left\{\log(H_t) - \log(L_t)\right\}\times 100,
\]
where \(H_t\) and \(L_t\) denote the daily high and low prices, respectively. This log-range proxy summarizes intraday price variability using only daily data and complements close-to-close returns by capturing information that is particularly relevant during periods of elevated market uncertainty. As documented in the range-based volatility literature \citep{Parkinson1980}, such measures provide a parsimonious and informative alternative to high-frequency volatility estimates, making them well suited for VaR and ES modeling when intraday data are unavailable.

\begin{table}[h]
\centering
\begingroup
\setlength{\tabcolsep}{4pt}        
\renewcommand{\arraystretch}{0.85} 
\caption{Descriptive statistics for daily Brent crude oil futures returns and high-low intraday range}\label{tab:Brent}
\tabcolsep=8pt
\scalebox{0.85}{
\begin{tabular}{lrrrrrrrr}
\toprule
Series & Sample size & Min & Max & Mean & Median & Std.\ Dev. & Skewness & Excess Kurtosis \\
\midrule
\multicolumn{9}{l}{\textit{In-sample}} \\
$r_t$ & 1004 & -8.106 & 13.639 & 0.057 & 0.138 & 2.114 & 0.161 & 3.912 \\
$R_t$ & 1004 &  0.000 & 11.108 & 2.774 & 2.395 & 1.605 & 1.680 & 4.299 \\
\midrule
\multicolumn{9}{l}{\textit{Out-of-sample}} \\
$r_t$ & 1000 & -27.976 & 19.077 & 0.018 & 0.248 & 3.048 & -1.471 & 17.079 \\
$R_t$ & 1000 &  0.589 & 44.098 & 3.878 & 3.172 & 3.041 & 5.108 & 45.955 \\
\bottomrule
\end{tabular}}
\vspace{0.2cm}

\begin{minipage}{0.85\linewidth}
\scriptsize
\textit{Note:} In-sample period: January 2016-December 2019.
Out-of-sample period: January 2020-December 2023.
\end{minipage}
\endgroup
\end{table}
\vspace{0.2cm}

In the empirical analysis, we compare the proposed skew Student-\(t\) (SKt)
model with two groups of competing models for joint VaR and ES forecasting.
The first group consists of ES-CAViaR-type models, including the ASL model
of \citet{Taylor2019}, implemented within a Bayesian framework following
\citet{RES2023}, and the threshold ASL (TASL) model of \citet{ASMBI2025}.
These models allow for asymmetric and regime-dependent tail-risk dynamics.
For a fair comparison, the second group consists of AR-GARCH models with
Student-\(t\) and skewed Student-\(t\) innovations, rather than Gaussian
innovations. We denote these two models by AR-GARCH-\(t\) and
AR-GARCH-st, respectively. Together, the competing models represent both
recent developments in VaR-ES modeling and GARCH-based alternatives with
flexible innovation distributions. A Bayesian framework is used to estimate
all models and generate one-step-ahead VaR and ES forecasts for Brent crude
oil futures returns.

\noindent\textbf{RES-CAViaR (ASL) model}
\begin{eqnarray}\label{RES-CAViaR}
&&Q_t(\tau) \;= \beta_0 +\; \beta_1\, Q_{t-1}(\tau) \;+\; \beta_2\, R_{t-1}
\;+\; \beta_3\, |r_{t-1}|\,\mathbb{I}(r_{t-1}<0), \\
&&ES_{t} = Q_{t}(\tau) - w_{t},  \nonumber\\
&&w_{t} =  \left\{\begin{array}{ll}
 \gamma_{1} + \gamma_{2} (Q_{t-1}(\tau) - r_{t-1}) + \gamma_{3} w_{t-1},& \mbox{if }\: r_{t-1} \leq Q_{t-1}(\tau) , \nonumber \\
 w_{t-1},& \mbox{otherwise},
\end{array}
      \right.
\end{eqnarray}

\noindent\textbf{RES-Threshold-CAViaR (TASL) model}
\begin{eqnarray}
Q_{t}(\tau)
&=&
\left\{
\begin{aligned}
& \beta_{1} + \beta_{2} Q_{t-1}(\tau)
  + \beta_{3} \left| R_{t-1} \right|,
  \quad \text{if }\: r_{t-1} \leq k,\\
& \beta_{4} + \beta_{5} Q_{t-1}(\tau)
  + \beta_{6} \left| R_{t-1} \right|,
  \quad \text{if }\: r_{t-1} > k,
\end{aligned}
\right. \\
ES_t
&=&
Q_t(\tau) - w_t, \nonumber \\
w_t
&=&
\begin{cases}
\gamma_1+\gamma_2\left(Q_{t-1}(\tau)-r_{t-1}\right)+\gamma_3 w_{t-1},
& \text{if }\: r_{t-1} \leq Q_{t-1}(\tau), \\
w_{t-1},
& \text{otherwise.}
\end{cases}
\nonumber
\end{eqnarray}
The \(Q_t(\tau)\) equation contains six parameters. To avoid over-parameterization, we include only one additional explanatory variable, \(R_t\), in this specification. The restrictions \(|\beta_2|<1\), \(|\beta_5|<1\), and \(|\gamma_3|<1\) are imposed to control the persistence of the recursive dynamics and to maintain stable recursive behavior.

Table \ref{tab:Brent} reports descriptive statistics for daily Brent Futures returns, \(r_t\), and high-low intraday range, \(R_t\), during the in-sample and out-of-sample periods. The out-of-sample period coincides with the COVID-19 pandemic, during which global lockdowns sharply reduce oil demand, while the 2020 Russia–Saudi Arabia oil price war further destabilizes the market \citep{OilWar2021}. These events generate extreme volatility in Brent futures, as reflected by the larger standard deviation, strong negative skewness, and substantially elevated excess kurtosis of returns and range-based volatility compared with the in-sample period.

\subsection{Results and discussion}

Tables~\ref{tab:forecast_1p} and~\ref{tab:forecast_25p} report the out-of-sample evaluation results for the competing models at the $1\%$ and $2.5\%$ risk levels, respectively. Because the proposed framework is Bayesian, the main comparison focuses on the predictive performance of the VaR and ES forecasts rather than on frequentist backtesting alone. The AL, FZ, and NZ scores provide joint assessments of VaR and ES accuracy, while the ES evaluation measure of \citet{Embrechts2005} provides an additional assessment of tail-loss severity beyond the VaR threshold. The UC, CC, and DQ tests are therefore reported as supplementary diagnostic information on VaR calibration.

At the $1\%$ level, the SKt model produces a violation rate of $1.1\%$, close to the nominal level, and attains the lowest AL, FZ, NZ, and ES evaluation values among the competing models. At the $2.5\%$ level, SKt matches the nominal violation rate and again yields the lowest AL, FZ, and NZ scores. Its ES evaluation value is higher than that of ASL and AR-GARCH-st, indicating that SKt does not dominate under every evaluation criterion. In short, the SKt model delivers consistently robust joint VaR-ES forecasting performance across both risk levels.

\begin{figure}
    \centering
    \includegraphics[width=0.9\textwidth]{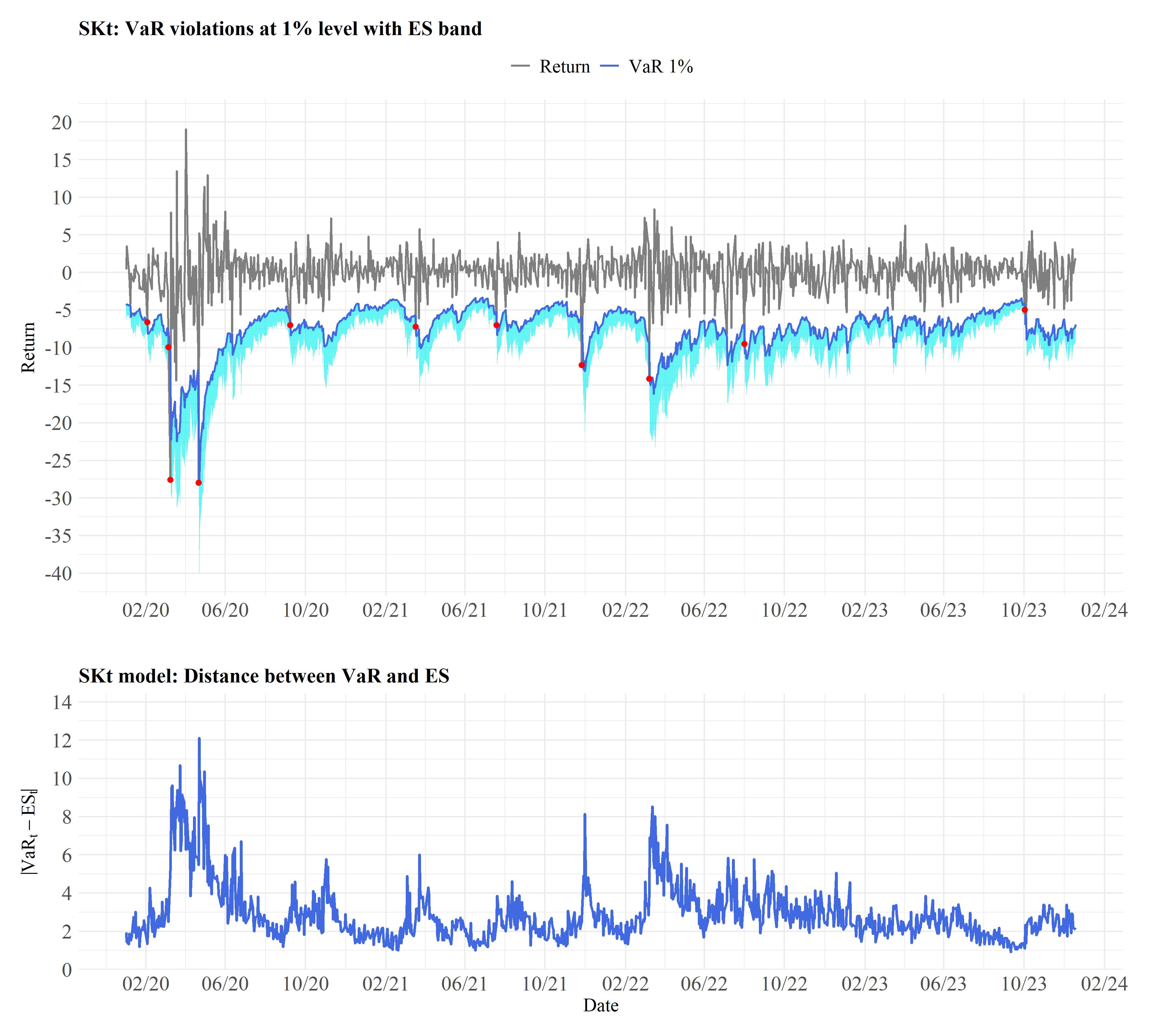}
    \caption{\small Top: one-day-ahead 1\% VaR forecasts (blue line) and ES
forecasts (shaded band) for the SKt model, with red dots indicating VaR violations. Bottom: distance between the VaR and ES forecasts, $|\rm{VaR}_t-\rm{ES}_t|$.}
    \label{VaR_plot}
\end{figure}

\begin{figure}[!htbp]
\begin{center}
\includegraphics[width=1.0\textwidth]{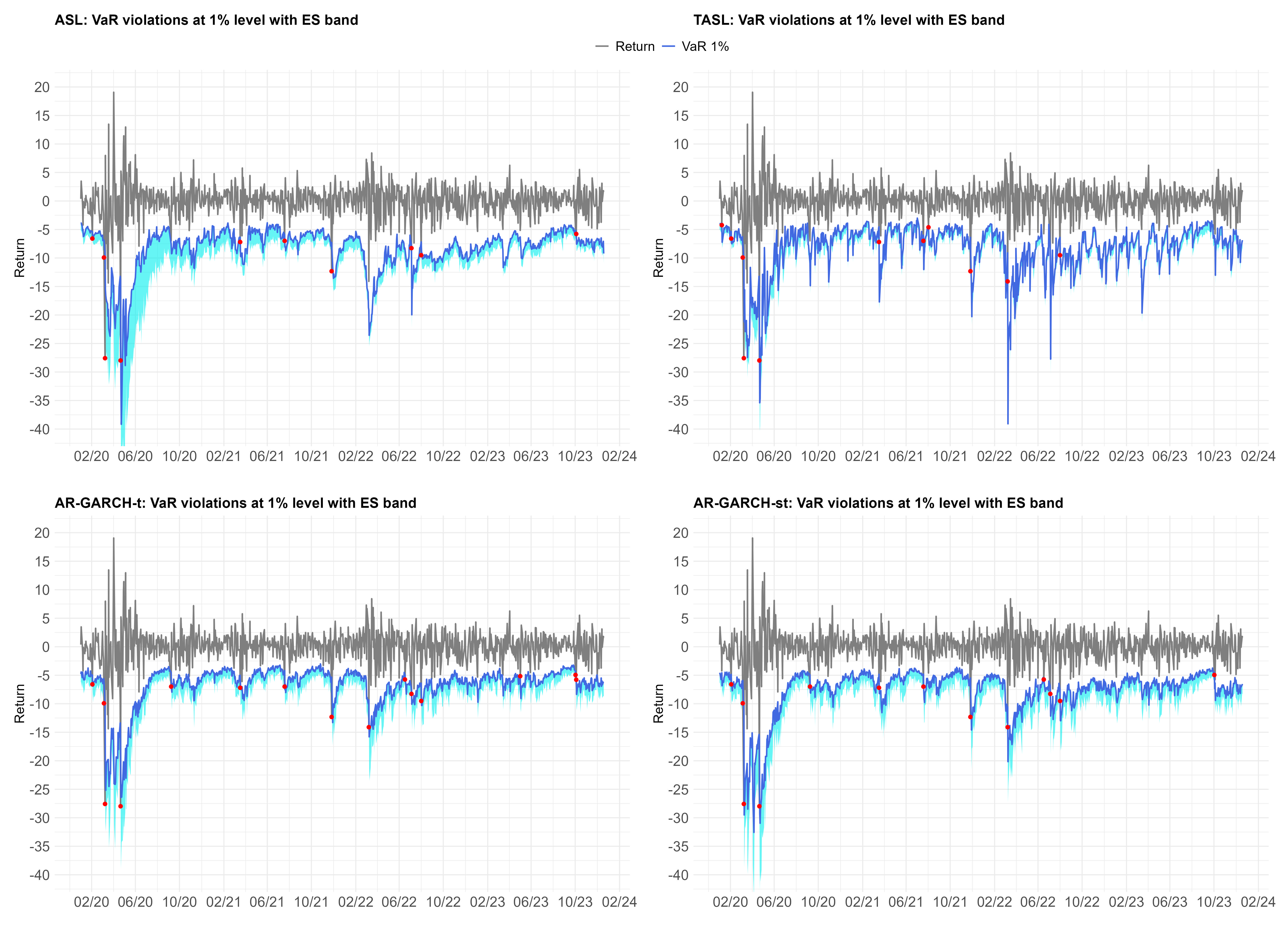}

\caption{\small
One-day-ahead 1\% VaR forecasts with ES bands for the four competing models. Red dots indicate VaR violations.}

\label{VaR_plot2}
\end{center}
\end{figure}

Figures~\ref{VaR_plot} and~\ref{VaR_plot2} show that VaR violations are most
concentrated during the severe market turmoil associated with the COVID-19
crisis in 2020, while violations are more dispersed over the remainder of the
forecast period. The lower panel of Figure~\ref{VaR_plot} reports the distance
between the VaR and ES forecasts for the SKt model. The ES-VaR gap widens
markedly during the COVID-19 crisis and increases again around the onset of the
Russia-Ukraine war in early 2022, although the latter episode is not associated
with a comparable clustering of VaR violations. In calmer periods, the gap
generally narrows. These patterns indicate that the SKt model allows the ES
forecast to adjust to changes in the severity of tail losses beyond the VaR
threshold, even when the frequency of VaR exceedances does not rise sharply.

\begin{figure}[htbp]
    \centering
    \includegraphics[width=0.95\textwidth]{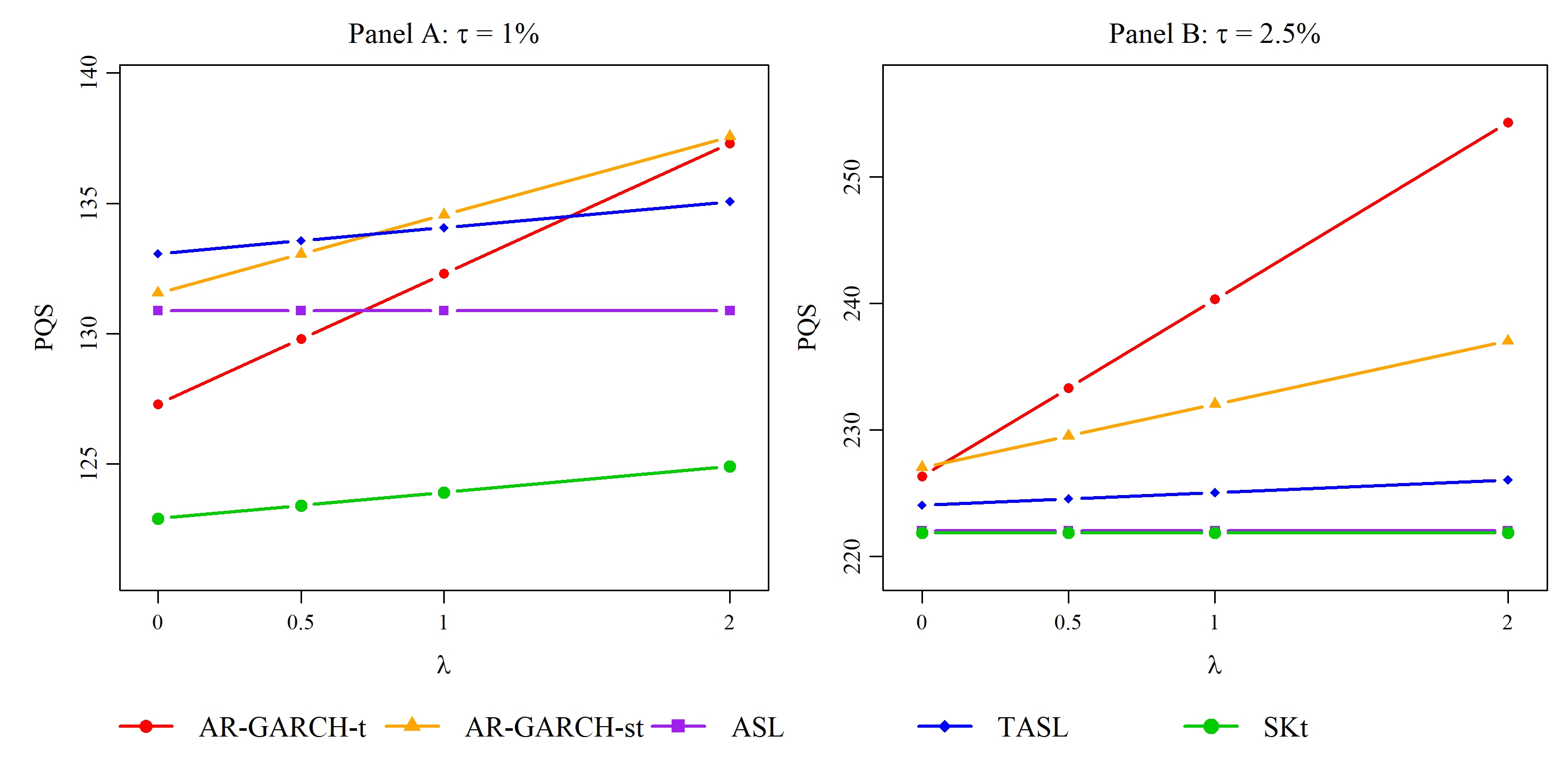}
 \caption{PQS under different penalty weights for $\tau=1\%$ (left) and
$\tau=2.5\%$ (right). At $\tau=2.5\%$, the SKt and ASL lines nearly
coincide, with PQS values of 221.8567 and 222.0004, respectively.}
    \label{fig:PQS_plot}
\end{figure}

Table~\ref{tab:PQS} shows that the SKt model attains the lowest PQS values
across all penalty weights at both $\tau=1\%$ and $\tau=2.5\%$.
At the $1\%$ level, SKt maintains a noticeable advantage over the competing
models despite its empirical violation rate of $1.1\%$, which is close to the
nominal level. At the $2.5\%$ level, SKt matches the nominal violation rate and
continues to yield the lowest PQS values, although its advantage over ASL is
small. The AR-GARCH-$t$, AR-GARCH-st, and TASL models generally produce higher
PQS values, with the differences increasing as the penalty weight rises for
models whose empirical violation rates deviate more from the nominal level.
Figure~\ref{fig:PQS_plot} further illustrates the favorable PQS performance of
SKt across the considered penalty weights at both risk levels.

\begin{table}[H]
\centering
\caption{Evaluation measures and backtesting results for VaR and ES forecasts at $\tau=1\%$.}
\label{tab:forecast_1p}
\small
\renewcommand{\arraystretch}{0.90}
\setlength{\tabcolsep}{8pt}

\begin{threeparttable}
\begin{tabular}{lccccc}
\toprule
Model & Violations & AL (\%) & FZ (\%) & NZ (\%) & ES evaluation \\
\midrule
AR-GARCH-t  & 15 & 344.89 & 243.70 & 346.82 & 2.2830 \\
AR-GARCH-st & 13 & 347.28 & 246.22 & 351.62 & 1.6122 \\
ASL         & 10 & 350.22 & 249.46 & 354.76 & 2.3018 \\
TASL        & 11 & 352.74 & 251.83 & 358.15 & 3.4408 \\
SKt         & 11 & 337.18 & 236.03 & 337.53 & 1.5209 \\
\midrule
Model & $\hat{p}$ (\%) & UC & CC & DQ & No. of rejections \\
\midrule
AR-GARCH-t  & 1.5 & 0.1390 & 0.1569 & 0.0676 & 0 \\
AR-GARCH-st & 1.3 & 0.3621 & 0.2425 & 0.2716 & 0 \\
ASL         & 1.0 & 1.0000 & 0.2262 & 0.1431 & 0 \\
TASL        & 1.1 & 0.7544 & 0.2581 & 0.1643 & 0 \\
SKt         & 1.1 & 0.7544 & 0.2581 & 0.2509 & 0 \\
\bottomrule
\end{tabular}
\begin{tablenotes}[flushleft]
\footnotesize
\item Notes: UC, CC, and DQ denote the $p$-values of the unconditional coverage,
conditional coverage, and dynamic quantile tests, respectively. The number of
rejections is based on the 5\% significance level. The ES evaluation follows
\citet{Embrechts2005}.
\end{tablenotes}
\end{threeparttable}
\end{table}

\begin{table}[H]
\centering
\caption{Evaluation measures and backtesting results for VaR and ES forecasts at $\tau=2.5\%$.}
\label{tab:forecast_25p}
\small
\renewcommand{\arraystretch}{0.90}
\setlength{\tabcolsep}{8pt}
\begin{threeparttable}
\begin{tabular}{lccccc}
\toprule
Model & Violations & AL (\%) & FZ (\%) & NZ (\%) & ES evaluation \\
\midrule
AR-GARCH-t  & 39 & 314.34 & 211.55 & 293.82 & 1.1986 \\
AR-GARCH-st & 30 & 314.12 & 211.55 & 293.88 & 0.9572 \\
ASL         & 25 & 312.13 & 209.55 & 291.69 & 0.6603 \\
TASL        & 26 & 314.38 & 211.98 & 294.15 & 1.6049 \\
SKt         & 25 & 311.13 & 208.42 & 290.32 & 1.1851 \\
\midrule
Model & $\hat{p}$ (\%) & UC & CC & DQ & No. of rejections \\
\midrule
AR-GARCH-t  & 3.9 & 0.0087 & 0.0297 & 0.0625 & 2 \\
AR-GARCH-st & 3.0 & 0.3259 & 0.6138 & 0.6932 & 0 \\
ASL         & 2.5 & 1.0000 & 0.9044 & 0.9636 & 0 \\
TASL        & 2.6 & 0.8405 & 0.9124 & 0.7377 & 0 \\
SKt         & 2.5 & 1.0000 & 0.9044 & 0.9042 & 0 \\
\bottomrule
\end{tabular}
\begin{tablenotes}[flushleft]
\footnotesize
\item Notes: UC, CC, and DQ denote the $p$-values of the unconditional coverage,
conditional coverage, and dynamic quantile tests, respectively. The number of
rejections is based on the 5\% significance level. The ES evaluation follows
\citet{Embrechts2005}.
\end{tablenotes}
\end{threeparttable}
\end{table}

\begin{table}[htbp]
\centering
\caption{Out-of-sample tail-risk forecasting performance at $\tau=1\%$ and $\tau=2.5\%$.}
\label{tab:PQS}
\small
\renewcommand{\arraystretch}{0.9}
\setlength{\tabcolsep}{8pt}
\begin{threeparttable}
\begin{tabular}{lccccc}
\toprule
\multicolumn{6}{c}{Panel A: $\tau=1\%$} \\
\midrule
Model & $\hat{p}$ (\%) & QS ($\lambda=0$) & $\lambda=0.5$ & $\lambda=1$ & $\lambda=2$ \\
\midrule
AR-GARCH-t  & 1.5 & 127.3002 & 129.8002 & 132.3002 & 137.3002 \\
AR-GARCH-st & 1.3 & 131.5618 & 133.0618 & 134.5618 & 137.5618 \\
ASL         & 1.0 & 130.8817 & 130.8817 & 130.8817 & 130.8817 \\
TASL        & 1.1 & 133.0678 & 133.5678 & 134.0678 & 135.0678 \\
SKt         & 1.1 & 122.9127 & 123.4127 & 123.9127 & 124.9127 \\
\midrule
\multicolumn{6}{c}{Panel B: $\tau=2.5\%$} \\
\midrule
Model & $\hat{p}$ (\%) & QS ($\lambda=0$) & $\lambda=0.5$ & $\lambda=1$ & $\lambda=2$ \\
\midrule
AR-GARCH-t  & 3.9 & 226.3062 & 233.3062 & 240.3062 & 254.3062 \\
AR-GARCH-st & 3.0 & 227.0165 & 229.5165 & 232.0165 & 237.0165 \\
ASL         & 2.5 & 222.0004 & 222.0004 & 222.0004 & 222.0004 \\
TASL        & 2.6 & 224.0443 & 224.5443 & 225.0443 & 226.0443 \\
SKt         & 2.5 & 221.8567 & 221.8567 & 221.8567 & 221.8567 \\
\bottomrule
\end{tabular}

\begin{tablenotes}[flushleft]
\footnotesize
\item Notes: $\hat{p}$ denotes the empirical VaR violation rate.
\end{tablenotes}
\end{threeparttable}
\end{table}

\subsection{Identification-based evaluation}

\begin{figure}[H]
    \centering
    \includegraphics[width=0.85\textwidth]{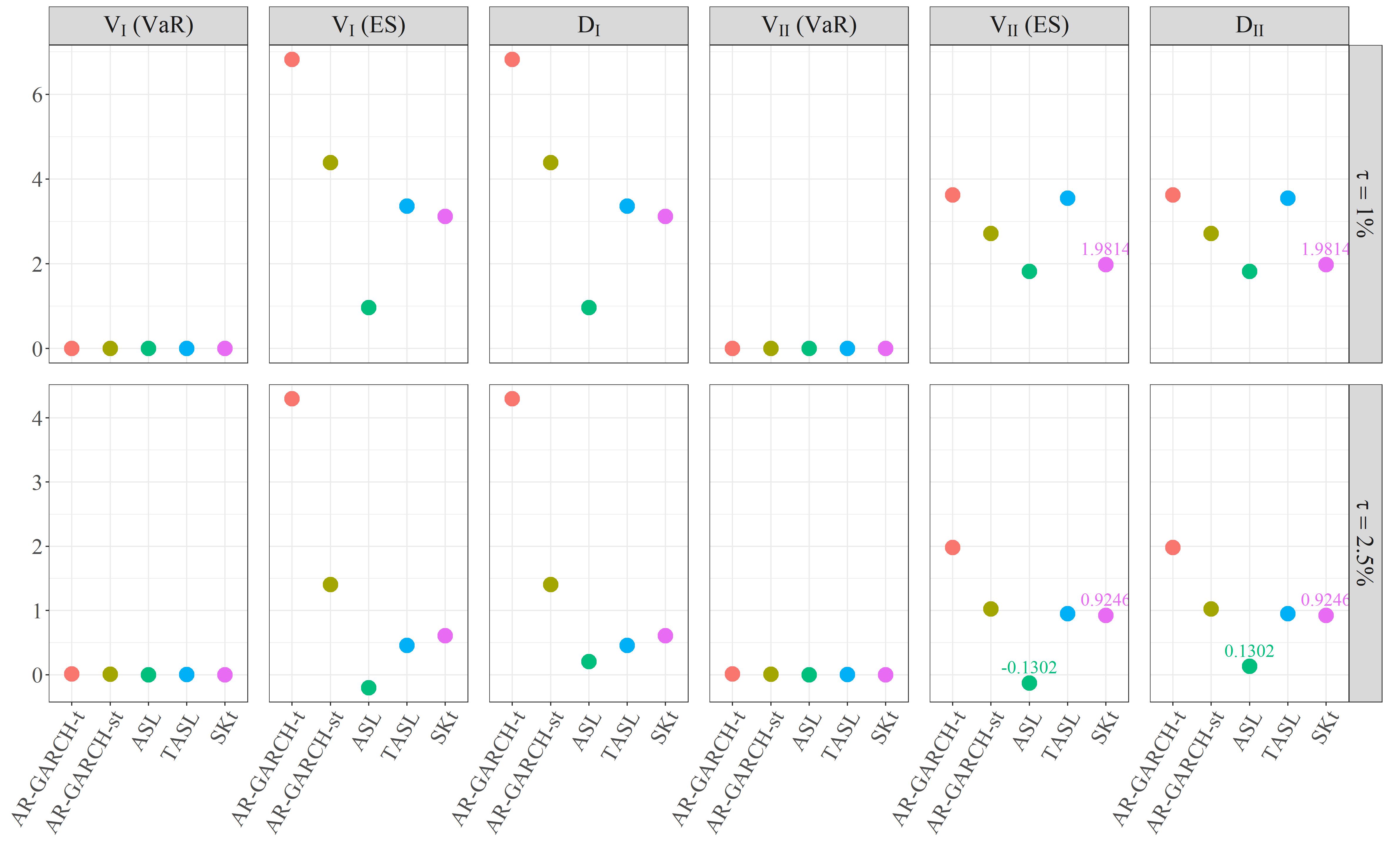}
    \caption{Identification-based evaluation measures for VaR-ES forecasts}
    \label{fig:ID_plot}
\end{figure}

Table~\ref{tab:ID} reports the identification-based evaluation of the joint
VaR-ES forecasts, while Figure~\ref{fig:ID_plot} provides a visual summary.
The signed components $V_{\mathrm{I},j}$ and $V_{\mathrm{II},j}$ indicate the
direction of deviations from the corresponding identification conditions,
whereas $D_{\mathrm{I}}$ and $D_{\mathrm{II}}$ summarize their overall
magnitudes. Because the VaR-related components are close to zero for several
models, the differences in identification-based performance arise mainly
from the ES-related components. ASL attains the smallest distances under
both identification functions at both risk levels, while SKt remains
competitive, particularly under $D_{\mathrm{II}}$, and generally
outperforms the AR-GARCH benchmarks.

These findings differ from the loss-based comparisons, where SKt attains
the lowest AL, FZ, and NZ scores at both risk levels. The results are not
necessarily contradictory, since scoring functions evaluate predictive
accuracy, whereas identification functions assess deviations from the
corresponding moment conditions. Moreover, positive and negative
identification errors may offset each other when averaged, so smaller
identification distances do not necessarily imply lower average
out-of-sample scoring losses.

\begin{table}[H]
\centering
\setlength{\tabcolsep}{4pt}
\renewcommand{\arraystretch}{0.9}
\caption{Identification-based evaluation of VaR-ES forecasts across five models.}
\label{tab:ID}

\begin{tabular}{lcccccc}
\toprule
\multicolumn{7}{c}{Panel A: $\tau=1\%$} \\
\midrule
Model & $V_{I,1}$ & $V_{I,2}$ & $D_{\mathrm{I}}$
      & $V_{II,1}$ & $V_{II,2}$ & $D_{\mathrm{II}}$ \\
\midrule
AR-GARCH-t  & 0.005 & 6.8225 & 6.8225 & 0.005 & 3.6264 & 3.6264 \\
AR-GARCH-st & 0.003 & 4.3887 & 4.3887 & 0.003 & 2.7134 & 2.7134 \\
ASL         & 0.000 & 0.9655 & 0.9655 & 0.000 & 1.8229 & 1.8229 \\
TASL        & 0.001 & 3.3637 & 3.3637 & 0.001 & 3.5496 & 3.5496 \\
SKt         & 0.001 & 3.1201 & 3.1201 & 0.001 & 1.9814 & 1.9814 \\
\midrule
\multicolumn{7}{c}{Panel B: $\tau=2.5\%$} \\
\midrule
Model & $V_{I,1}$ & $V_{I,2}$ & $D_{\mathrm{I}}$
      & $V_{II,1}$ & $V_{II,2}$ & $D_{\mathrm{II}}$ \\
\midrule
AR-GARCH-t  & 0.014 & 4.2990 & 4.2991 & 0.014 & 1.9808 & 1.9808 \\
AR-GARCH-st & 0.005 & 1.4031 & 1.4031 & 0.005 & 1.0221 & 1.0221 \\
ASL         & 0.000 & -0.2038 & 0.2038 & 0.000 & -0.1302 & 0.1302 \\
TASL        & 0.001 & 0.4575 & 0.4575 & 0.001 & 0.9490 & 0.9490 \\
SKt         & 0.000 & 0.6050 & 0.6050 & 0.000 & 0.9246 & 0.9246 \\
\bottomrule
\end{tabular}

\end{table}

\subsection{Posterior estimation results}

Table~\ref{tab:posterior_skt} reports the posterior summaries for the SKt model
at $\tau=1\%$ and $\tau=2.5\%$ for the fifth out-of-sample forecast, where
$r_{n+1}=-4.234$. The quantile dynamics differ across the two risk levels,
most notably in the greater persistence at $\tau=1\%$, as reflected by the
larger estimate of $\phi_1$. Although $\phi_0$ is less negative at $\tau=1\%$,
its magnitude should not be interpreted in isolation because the conditional
quantile also depends on $\phi_1$ and the remaining covariate effects. 
To facilitate comparison of the intercept and persistence components,
the reparameterization $\phi_0=\mu(1-\phi_1)$ gives
$\mu=\phi_0/(1-\phi_1)$. The posterior draws of $\mu$ are more negative
at $\tau=1\%$ than at $\tau=2.5\%$. However, because the conditional
quantile also depends on the covariate effects, $\mu$ alone does not
represent the overall conditional quantile level.

The negative $\gamma_3$ at both risk levels indicates an asymmetric volatility
response to lower-tail events. The posterior estimates of $\nu$, around 6.5,
support heavy-tailed innovations, while $\alpha$ remains close to 0.53 at both
risk levels, suggesting mild and stable skewness. 
In sum, the results show noticeable differences in the quantile and volatility
dynamics across the two risk levels, whereas the tail thickness and skewness
of the SKt innovations remain similar.

As an additional robustness analysis, we re-estimate the model using the full
sample by combining the original in-sample and out-of-sample periods, which
increases the sample size to approximately 2,000 observations. The posterior
estimates are generally similar to those obtained from the original estimation
window, indicating that the parameter estimates remain stable across the two
sample designs.

\begin{figure}[htbp]
    \centering
    \includegraphics[width=0.48\textwidth]{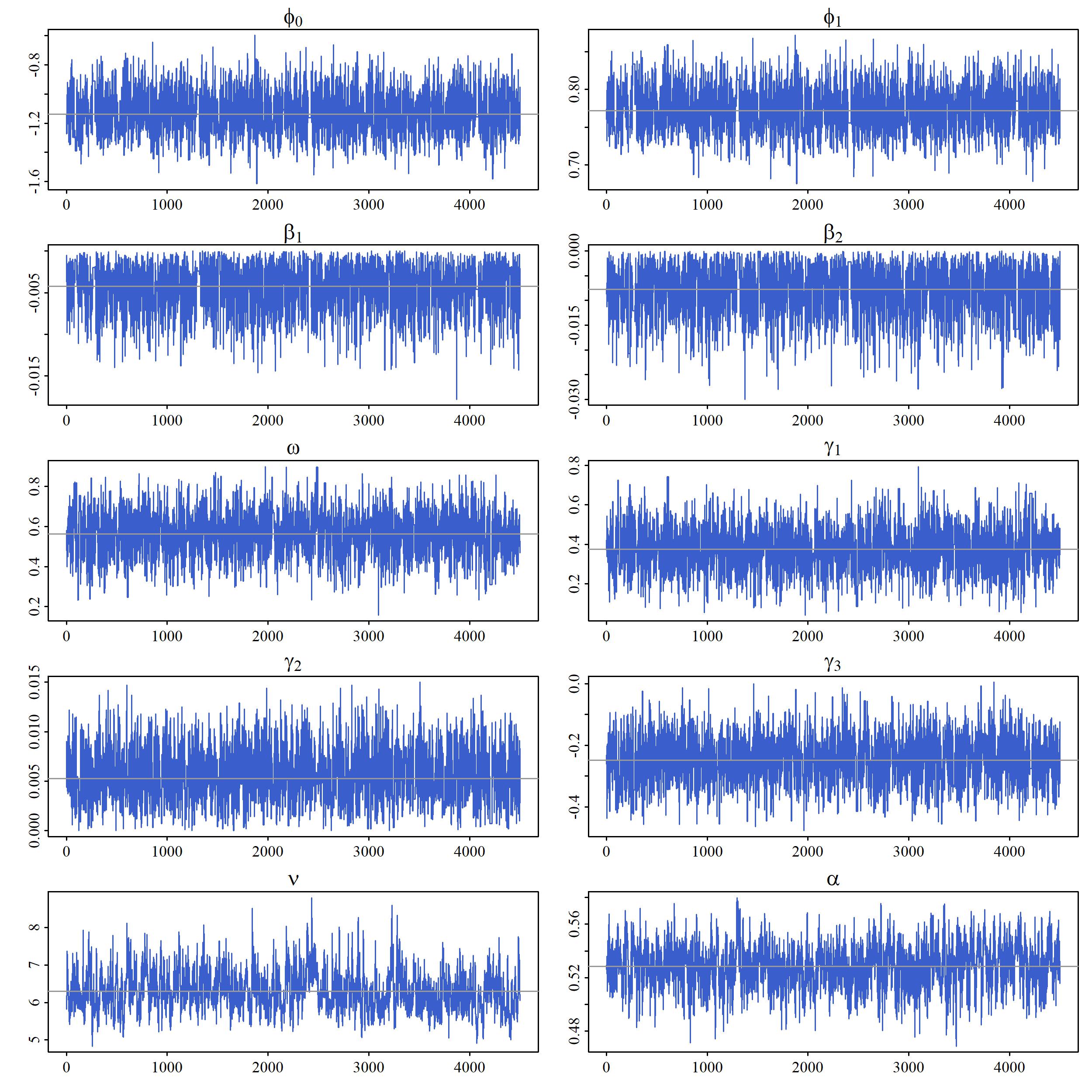}
    \hfill   
    \includegraphics[width=0.48\textwidth]{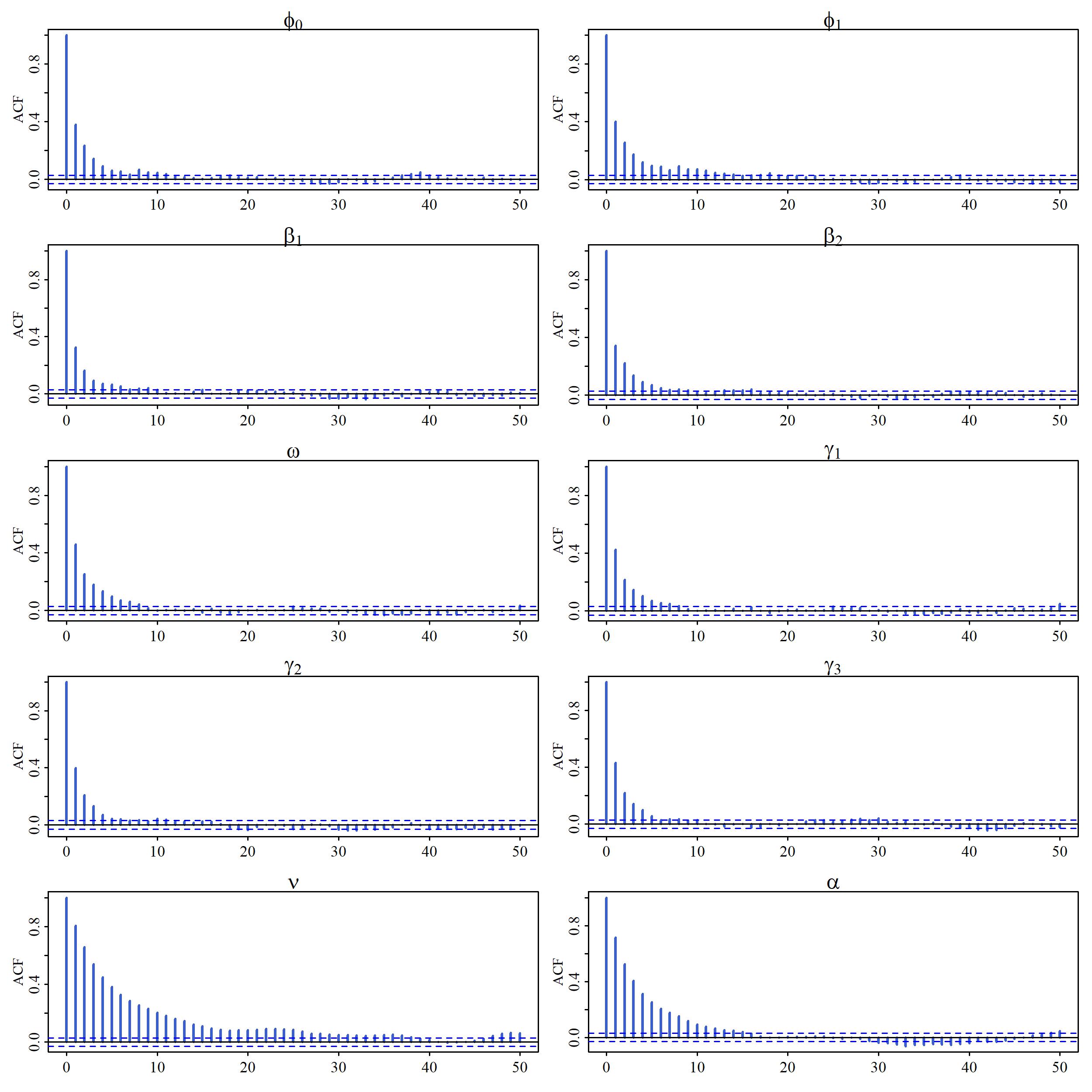}
    \caption{Trace and ACF plots of the MCMC draws from the SKt model at the \(1\%\) risk level after discarding the burn-in period.}
    \label{fig:MCMC}
\end{figure}

Figure~\ref{fig:MCMC} presents the trace plots and ACF (autocorrelation functions) plots 
of the posterior draws for the SKt model at the \(1\%\) risk level after discarding the burn-in period. The trace plots show stable fluctuations around constant levels for all parameters, with no visible trend or systematic drift, indicating good mixing of the Markov chains. The ACF plots further show that the autocorrelations decay quickly for all parameters. The diagnostic plots provide no evidence of serious convergence problems and support the adequacy of the MCMC output for posterior inference.

\begin{table}[H]
\centering
\begingroup
\setlength{\tabcolsep}{8pt}
\renewcommand{\arraystretch}{0.8}
\caption{Posterior summary statistics for the SKt model at $\tau=1\%$ and $\tau=2.5\%$.}
\label{tab:posterior_skt}
\begin{tabular}{llrrrrr}
\hline
Risk level & Parameter & Mean & Median & Std. Dev. & 2.5\% & 97.5\% \\
\hline
\multirow{10}{*}{$\tau=1\%$}
& $\phi_0$   & -1.1426 & -1.1469 & 0.1562 & -1.4247 & -0.8357 \\
& $\phi_1$   &  0.7706 &  0.7709 & 0.0323 &  0.7091 &  0.8340 \\
& $\beta_1$  & -0.0043 & -0.0038 & 0.0029 & -0.0112 & -0.0002 \\
& $\beta_2$  & -0.0078 & -0.0070 & 0.0053 & -0.0198 & -0.0004 \\
& $\omega$   &  0.5622 &  0.5647 & 0.1177 &  0.3091 &  0.7935 \\
& $\gamma_1$ &  0.3747 &  0.3693 & 0.1215 &  0.1440 &  0.6324 \\
& $\gamma_2$ &  0.0053 &  0.0051 & 0.0028 &  0.0006 &  0.0112 \\
& $\gamma_3$ & -0.2485 & -0.2475 & 0.0808 & -0.4132 & -0.0914 \\
& $\nu$      &  6.3155 &  6.2671 & 0.5394 &  5.4098 &  7.4896 \\
& $\alpha$   &  0.5284 &  0.5287 & 0.0163 &  0.4961 &  0.5600 \\
\hline
\multirow{10}{*}{$\tau=2.5\%$}
& $\phi_0$    & -1.6836 & -1.6852 & 0.1967 & -2.0755 & -1.3126 \\
& $\phi_1$    &  0.5529 &  0.5535 & 0.0539 &  0.4462 &  0.6548 \\
& $\beta_1$   & -0.0079 & -0.0069 & 0.0057 & -0.0210 & -0.0004 \\
& $\beta_2$   & -0.0131 & -0.0119 & 0.0089 & -0.0333 & -0.0008 \\
& $\omega$    &  0.4524 &  0.4485 & 0.0726 &  0.3241 &  0.6093 \\
& $\gamma_1$  &  0.4768 &  0.4787 & 0.0713 &  0.3190 &  0.6068 \\
& $\gamma_2$  &  0.0064 &  0.0058 & 0.0042 &  0.0003 &  0.0157 \\
& $\gamma_3$  & -0.3035 & -0.3037 & 0.0730 & -0.4501 & -0.1684 \\
& $\nu$       &  6.4650 &  6.3972 & 0.6106 &  5.4825 &  7.8797 \\
& $\alpha$    &  0.5278 &  0.5283 & 0.0168 &  0.4940 &  0.5595 \\
\hline
\end{tabular}
\endgroup
\end{table}


The competing models are estimated within a Bayesian framework, with the main assessment focusing on their out-of-sample predictive performance using joint VaR-ES scoring measures. As a supplementary frequentist comparison, Table~\ref{tab:DM_FZ_compare} reports pairwise DM statistics based on the FZ score, together with Newey-West adjusted statistics accounting for possible serial dependence in the loss differentials.  Negative entries indicate that
the model in the row has a lower average FZ loss than the model in the column.
Both the ordinary and Newey-West adjusted statistics generally favor SKt over
the four competing models, although the strength of the evidence varies across
comparisons. Under the Newey-West adjustment, the differences are statistically
significant for AR-GARCH-st and TASL, whereas those relative to AR-GARCH-$t$
and ASL are not statistically significant at conventional levels. Thus, the DM
results provide supplementary evidence of the competitive joint VaR-ES
forecasting performance of SKt, while the primary conclusions remain based on
the predictive scoring measures within the Bayesian forecasting analysis.

\begin{table}[ht]
\centering
\setlength{\tabcolsep}{4pt}
\renewcommand{\arraystretch}{0.8}
\caption{Pairwise DM statistics based on the FZ score
\((\tau=0.01)\).}
\label{tab:DM_FZ_compare}

\begin{tabular}{lccccc}
\hline
\multicolumn{6}{l}{{Ordinary DM statistics}}\\
& AR-GARCH-t & AR-GARCH-st & ASL & TASL & SKt \\
\hline
AR-GARCH-t  & ---    & -0.508 & -0.603 & -1.153 &  1.120 \\
AR-GARCH-st &  0.508 & ---    & -0.331 & -0.726 &  1.938 \\
ASL         &  0.603 &  0.331 & ---    & -0.342 &  1.614 \\
TASL        &  1.153 &  0.726 &  0.342 & ---    &  2.423 \\
SKt         & -1.120 & -1.938 & -1.614 & -2.423 & --- \\
\hline
\multicolumn{6}{l}{{Newey-West adjusted DM statistics}}\\
& AR-GARCH-t & AR-GARCH-st & ASL & TASL & SKt \\
\hline
AR-GARCH-t  & ---    & -0.509 & -0.641 & -1.274 &  1.032 \\
AR-GARCH-st &  0.509 & ---    & -0.365 & -0.869 &  2.123 \\
ASL         &  0.641 &  0.365 & ---    & -0.331 &  1.476 \\
TASL        &  1.274 &  0.869 &  0.331 & ---    &  2.260 \\
SKt         & -1.032 & -2.123 & -1.476 & -2.260 & --- \\
\hline
\multicolumn{6}{p{12.5cm}}{\footnotesize
Notes: Entries report pairwise DM statistics using the FZ score as
the loss function. The upper panel reports the ordinary DM statistics,
whereas the lower panel reports the Newey-West adjusted statistics.
Negative values indicate that the model in the row has a lower average
FZ score and hence better predictive performance than the model in the
column.}
\end{tabular}
\end{table}

\clearpage
\section{Conclusion}
This study proposes a flexible framework for the joint modeling and forecasting of VaR and ES, with particular emphasis on capturing skewness and heavy-tailed behavior in financial returns. The target skew-$t$ distribution links asymmetry directly to the VaR-related quantile parameter rather than imposing a common skewness structure on the entire distribution. This feature allows the lower-tail behavior relevant to VaR and ES forecasting to be modeled more directly, thereby providing a flexible framework for characterizing extreme financial losses. The proposed specification extends existing approaches by incorporating a skewed heavy-tailed structure within a unified framework, while retaining the ALD as a special case and preserving a coherent linkage between VaR and ES. For each prespecified risk level $\tau$, the model defines a corresponding conditional tail-risk process, so different values of $\tau$ may lead to different parameter estimates and dynamic paths for VaR and ES. The Bayesian estimation procedure facilitates flexible inference and uncertainty quantification. The simulation study shows that the proposed Bayesian procedure recovers the model parameters well and provides accurate one-step-ahead VaR and ES forecasts under designs calibrated to Brent crude oil futures data.

To strengthen the methodological contribution, this study does not rely solely on standard backtesting procedures or routine forecast comparisons. We incorporate a PQS to evaluate tail-risk forecasts while accounting for VaR exceedance behavior. In addition, since valid joint VaR and ES forecasts should satisfy the corresponding identification conditions, we construct summary measures based on the empirical deviations of the identification functions from zero. These measures provide additional diagnostic information on the joint adequacy of VaR and ES forecasts and complement conventional loss-based comparisons.

Empirical results indicate that VaR calibration is generally satisfactory across the competing models, while the relative ranking of models varies more noticeably across the ES-related and joint VaR-ES evaluation criteria. The SKt model performs strongly under several loss-based measures and attains accurate violation rates at both risk levels, although its relative performance varies across the identification-based criteria, where ASL also performs favorably. These results suggest that flexible skewed and heavy-tailed specifications can improve tail-risk forecasting, although their advantages depend on the particular aspect of VaR-ES performance being evaluated. Future research may extend the framework to multivariate settings with dynamic dependence structures and further investigate Bayesian approaches to predictive model comparison.

\appendix\section{Appendix}\label{app:quantile}

\paragraph{Relationship Between the Skewness Parameter and the Quantile Level.}
Let $Z_t$ denote the standardized SKt innovation associated with the
two-piece construction in Equation \eqref{eq:skt_mixture}. The conditional return
can be written as
$$
r_t=Q_t(\tau)-\sigma_t q_\tau+\sigma_t Z_t,
\quad
q_\tau = F_Z^{-1}(\tau;\nu,\alpha).
$$
By construction, the two pieces of the SKt density join at $Z_t=0$, and
the skewness parameter $\alpha$ determines the probability mass to the
left of this point:
$$
F_Z(0)=\Pr(Z_t\leq0)=\alpha.
$$
It follows that
$$
\Pr\{r_t\leq Q_t(\tau)-\sigma_tq_\tau\}
=
\Pr(Z_t\leq0)
=
\alpha.
$$
On the other hand, since $\sigma_t>0$,
$$
\begin{aligned}
\Pr\{r_t\leq Q_t(\tau)\}
&=
\Pr\{\sigma_t(Z_t-q_\tau)\leq0\} \\
&=
\Pr(Z_t\leq q_\tau)
=
F_Z(q_\tau)
=
\tau.
\end{aligned}
$$
Hence, $Q_t(\tau)$ is the conditional $\tau$th quantile, whereas
$Q_t(\tau)-\sigma_t q_\tau$ is the joining point of the two-piece SKt
density, with $F_Z(0)=\alpha$. Thus, $q_\alpha=0$, and when
$\tau=\alpha$, the joining point coincides with the target conditional
quantile:
\[
Q_t(\tau)-\sigma_t q_\tau=Q_t(\tau).
\]
In general, $\alpha$ controls the asymmetry of the SKt distribution,
whereas $\tau$ specifies the target conditional quantile level; therefore,
$\alpha$ need not be close to $\tau$.

\section*{Acknowledgements}

The authors thank the Editor-in-Chief, the Associate Editor, and the referee
for their time and constructive comments that helped to improve the manuscript.
Cathy W.~S. Chen's research is supported by the National Science and
Technology Council, Taiwan (NSTC 115-2123-M-035-001 and
NSTC 112-2118-M-035-001-MY3). Edward Lin's research is supported by the
National Science and Technology Council, Taiwan
(NSTC 113-2118-M-029-001-MY2). Yasuhiro Omori's research is supported by
JSPS KAKENHI Grant Number 24H00142.

 \clearpage
\bibliographystyle{unsrtnat}
\bibliography{bibliography}

\end{document}